\documentclass[twocolumn,trackchanges]{aastex701}
\usepackage{subcaption}
\usepackage{url}
\usepackage{braket}
\usepackage{booktabs}
\usepackage{newunicodechar}
\usepackage{makecell}
\usepackage{pifont}
\usepackage{forest}
\usepackage{dirtree}
\usepackage[dvipsnames]{xcolor}
\newunicodechar{−}{-}

\begin{document}

\title{Prompt Engineering for Multi-Modal Recognition of TDE Candidates in the WFST Survey}

\author[orcid=0000-0003-4700-348X]{Chengyi Wang}
\affiliation{Department of Astronomy, University of Science and Technology of China, Hefei, 230026, China}
\affiliation{School of Astronomy and Space Sciences, University of Science and Technology of China, Hefei, 230026, China}
\email{chengyi_wang@ustc.edu.cn}

\author[orcid=0009-0006-8112-0187]{Mingxin Wu}
\affiliation{Department of Astronomy, University of Science and Technology of China, Hefei, 230026, China}
\affiliation{School of Astronomy and Space Sciences, University of Science and Technology of China, Hefei, 230026, China}
\email{wmx112611226@mail.ustc.edu.cn}  

\author[0000-0002-7152-3621]{Ning Jiang}
\affiliation{Department of Astronomy, University of Science and Technology of China, Hefei, 230026, China}
\affiliation{School of Astronomy and Space Sciences, University of Science and Technology of China, Hefei, 230026, China}
\email{jnac@ustc.edu.cn}  

\author{Wentao Luo}
\affiliation{Hefei Institute of Technology, Hefei, 230026, China}
\email{wtluo@ustc.edu.cn}

\author{Tinggui Wang}
\affiliation{Department of Astronomy, University of Science and Technology of China, Hefei, 230026, China}
\affiliation{School of Astronomy and Space Sciences, University of Science and Technology of China, Hefei, 230026, China}
\email{twang@ustc.edu.cn}

\author{Binyang Liu}
\affiliation{Purple Mountain Observatory, Chinese Academy of Sciences, Nanjing 210023, China}
\affiliation{School of Astronomy and Space Sciences, University of Science and Technology of China, Hefei, 230026, China}
\email{byliu@pmo.ac.cn}

\author{Lulu Fan}
\affiliation{Department of Astronomy, University of Science and Technology of China, Hefei, 230026, China}
\affiliation{Institute of Deep Space Sciences, Deep Space Exploration Laboratory, Hefei 230026, China}
\affiliation{College of Physics, Guizhou University, Guiyang 550025, China}
\email{llfan@ustc.edu.cn}

\author{Jie Lin}
\affiliation{Department of Astronomy, University of Science and Technology of China, Hefei, 230026, China}
\affiliation{School of Astronomy and Space Sciences, University of Science and Technology of China, Hefei, 230026, China}
\email{linjie2019@ustc.edu.cn}

\author{Minxuan Cai}
\affiliation{Department of Astronomy, University of Science and Technology of China, Hefei, 230026, China}
\affiliation{School of Astronomy and Space Sciences, University of Science and Technology of China, Hefei, 230026, China}
\email{caimx@mail.ustc.edu.cn}

\author{Zelin Xu}
\affiliation{Department of Astronomy, University of Science and Technology of China, Hefei, 230026, China}
\affiliation{School of Astronomy and Space Sciences, University of Science and Technology of China, Hefei, 230026, China}
\email{sa21022025@mail.ustc.edu.cn}

\author{Xianzhong Zheng}
\affiliation{Tsung-Dao Lee Institute and Key Laboratory for Particle Physics, Astrophysics and Cosmology, Ministry of Education, Shanghai Jiao Tong University, Shanghai, 201210, China}
\email{xzzheng@sjtu.edu.cn}

\author{Xu Kong}
\affiliation{Department of Astronomy, University of Science and Technology of China, Hefei, 230026, China}
\affiliation{Institute of Deep Space Sciences, Deep Space Exploration Laboratory, Hefei 230026, China}
\affiliation{College of Physics, Guizhou University, Guiyang 550025, China}
\email{xkong@ustc.edu.cn}

\author{Yongquan Xue}
\affiliation{Department of Astronomy, University of Science and Technology of China, Hefei, 230026, China}
\affiliation{School of Astronomy and Space Sciences, University of Science and Technology of China, Hefei, 230026, China}
\email{xuey@ustc.edu.cn}

\author{Wen Zhao}
\affiliation{Department of Astronomy, University of Science and Technology of China, Hefei, 230026, China}
\affiliation{School of Astronomy and Space Sciences, University of Science and Technology of China, Hefei, 230026, China}
\email{wzhao7@ustc.edu.cn}

\author{Feng Li}
\affiliation{State Key Laboratory of Particle Detection and Electronics, University of Science and Technology of China, Hefei 230026, China}
\email{phonelee@ustc.edu.cn}

\author{Jian Wang}
\affiliation{Institute of Deep Space Sciences, Deep Space Exploration Laboratory, Hefei 230026, China}
\affiliation{State Key Laboratory of Particle Detection and Electronics, University of Science and Technology of China, Hefei 230026, China}
\email{wangjian@ustc.edu.cn}

\author{Hongfei Zhang}
\affiliation{State Key Laboratory of Particle Detection and Electronics, University of Science and Technology of China, Hefei 230026, China}
\email{nghong@ustc.edu.cn}

\author{Qingfeng Zhu}
\affiliation{Department of Astronomy, University of Science and Technology of China, Hefei, 230026, China}
\affiliation{School of Astronomy and Space Sciences, University of Science and Technology of China, Hefei, 230026, China}
\email{zhuqf@ustc.edu.cn}

\author{Ming Liang}
\affiliation{National Optical Astronomy Observatory (NSF's National Optical-Infrared Astronomy Research Laboratory) 950 N Cherry Ave. Tucson Arizona 85726, USA}
\email{liangming@gmail.com}

\author{Hairen Wang}
\affiliation{Purple Mountain Observatory, Chinese Academy of Sciences, Nanjing 210023, China}
\affiliation{School of Astronomy and Space Sciences, University of Science and Technology of China, Hefei, 230026, China}
\email{hairenwang@pmo.ac.cn}


\begin{abstract}
The rapidly growing number of tidal disruption event (TDE) candidates from time-domain surveys such as the Zwicky Transient Facility (ZTF) and the Wide Field Survey Telescope (WFST) demands efficient candidate selection, while spectroscopic follow-up resources remain limited. In addition, the WFST $u$-band data provide valuable information for TDE classification that was rarely available in previous surveys. To exploit these data, we develop a prompting pipeline based on large language models (LLMs) for preliminary TDE classification, which aims to exclude sources clearly inconsistent with TDEs while retaining low-confidence candidates for further investigation. The pipeline analyses light curves and images in a multimodal framework and incorporates few-shot examples to improve classification. We evaluate the method with both ZTF and WFST data. For the ZTF sample, the pipeline achieves an optimistic TDE recall of $84.2\%$ (including low-confidence candidates), with few supernovae (SNe) or AGNs misclassified as TDEs. For a test WFST map-filter, the pipeline recovers all spectroscopically confirmed TDEs with at least 27 observations. These results demonstrate the potential of LLM-based prompting as an efficient approach to screening TDE candidates before spectroscopic follow-up. We also separate the scientific and engineering components, allowing the pipeline to support a wide range of research topics.
\end{abstract}

\keywords{
\uat{Tidal disruption}{1696}  ---
\uat{Classification}{1907} --- \uat{Time series analysis}{1916} --- \uat{Time domain astronomy}{2109} --- \uat{High Energy astrophysics}{739}}

\section{Introduction} 
Over the past decade, the rapid growth of astronomical data has brought time-domain astronomy into a new era of large-scale, systematic surveys. Surveys such as the Zwicky Transient Facility (ZTF; \citealp{2019PASP..131a8002B, 2019PASP..131g8001G}), ATLAS \citep{2018AJ....156..241T}, Pan-STARRS \citep{2016arXiv161205560C, 2020ApJS..251....7F}, and ASAS-SN \citep{2017PASP..129j4502K} have greatly increased the volume of available time-domain data. In the future, the Legacy Survey of Space and Time (LSST, \citealp{2019ApJ...873..111I}) will further expand the scale of transient surveys. Most recently, the Wide Field Survey Telescope (WFST, \citealp{2023SCPMA..6619512W,2025ApJS..278...29L, 2025arXiv250115018C}) has begun providing deep and high-cadence observations, covering approximately 8000 square degrees. 

The WFST survey comprises two main components. The wide-field survey covers more than 8000 square degrees with a designed cadence of 3--4 days, observing in two of the $u$, $g$, and $r$ bands each night. The deep-field survey observes approximately 700 square degrees in three bands with a one-day cadence \citep{2024RAA....24a5003C}. One of the primary scientific goals of WFST is to search for tidal disruption events (TDEs) \citep{2022MNRAS.513.2422L}. A TDE occurs when a star passes within the tidal radius of a supermassive black hole (SMBH) and is torn apart; roughly half of the stellar debris falls back to the SMBH and powers a luminous flare that lasts for months to years \citep{1988Natur.333..523R,2021ARA&A..59...21G}. TDEs therefore illuminate otherwise dormant SMBHs and provide a unique laboratory for studying accretion and outflows. With its 2.5\,m aperture, greater depth than previous time-domain surveys such as ZTF, and $u$-band coverage, WFST extends TDE discovery to fainter events and higher redshifts. This is demonstrated by the recent detection of two faint TDEs \citep{wu2026fainttidaldisruptionevents} and of the highest-redshift ($z\sim1$) nonjetted TDE to date \citep{2026ApJ..1004L..10Z}.

Optically selected TDEs are photometrically characterised by nuclear locations, blue colors, and nearly constant blackbody temperatures of a few $\times10^4$\,K. These signatures, however, are not unique. Both TDEs and supernovae (SNe) show single-peaked, rise--decline light curves, and AGN flares can closely mimic TDE light curves, so photometric classification alone suffers from a fundamental degeneracy \citep{2021SSRv..217...54Z}. Secure classification therefore relies on spectroscopy, in which TDEs show either broad hydrogen and/or helium emission lines or a featureless blue continuum \citep{2021ApJ...908....4V,2023ApJ...942....9H}. Given the limited spectroscopic follow-up resources, the efficient selection of high-confidence TDE candidates in wide-field surveys is crucial.


 Beyond classical photometric criteria, such as color, color evolution, host-nucleus offset, and rise and decline timescales, supervised machine-learning methods have increasingly been adopted to select TDE candidates from optical light curves. These include  neural networks
\citep{2019PASP..131k8002M, 2024ApJ...965L..14S}, random-forest classifiers \citep{2023ApJ...949..113G}, 
anomaly-detection pipelines \citep{2022MNRAS.517..393M} and Transformer-based TDE classifier \citep{2026ApJ...999..181Z}. 
However, for future surveys, light curves obtained from different instruments may not be directly applicable to models trained on data from ``Other" surveys because of differences in observational strategies, filter systems, and cadence distributions \citep{2019AJ....158..257B}. Classifiers designed for next-generation surveys therefore face the same domain-transfer challenge \citep{2025A&A...703A..95B}. In addition, constructing sufficiently large and representative labelled datasets is difficult for new surveys, which have few existing catalogues. Developing a more efficient and explainable approach for identifying TDE-like light curves is thus an important goal for future time-domain surveys. 

In this work, we propose a new framework to identify TDE-like light curves from the WFST survey through \textbf{prompt engineering} with large language models (LLMs) \citep{2020NeurIPS..33.1877B}, rather than relying on extensive labelled training datasets. The advantages of this approach are twofold. First, it reduces the computational cost and data requirements associated with training dedicated models \citep{2021arXiv210713586L, 2022arXiv220607682W}. Second, in addition to providing classification scores, the framework can generate human-readable JSON outputs that summarise the reasoning behind different classification results. Recent studies have demonstrated the potential of LLMs in astronomical applications, including transient classification and interpretation \citep{2025NatAs...9.1869S}. Additional advantages of prompting, including its lower hardware requirements, adaptability to new scientific tasks, and ease of extending the classification framework, are summarised in Tab. \ref{tab:prompting_vs_finetuning}. Prompting does not require a large labelled training dataset, making it suitable for addressing the lack of $u$-band observations in transient classification.

The zero-shot \citep{2022arXiv220511943K} and few-shot learning capabilities \citep{2020NeurIPS..33.1877B} of LLMs allow us to guide the model using a small number of representative light curves rather than constructing a large labeled training dataset. We further incorporate standard and chain-of-thought (CoT) prompting strategies \citep{2022arXiv2201.11903W, 2022arXiv220311171W}, using standard prompting as the default mode and CoT prompting to provide step-by-step physical reasoning for sources classified as ``Unsure".

In this paper, we introduce the workflow of our framework in Sec.~\ref{sec:Method}. We present the classification results in Sec.~\ref{sec:result}. Finally, we summarise our conclusions in Sec.~\ref{sec:conclusion}.

\begin{table*}
\centering
\begin{tabular}{lcc}
\hline
Property & LLM prompting & Traditional machine learning \\
\hline
Training data & No additional requirement & Requires labelled training data \\
Multimodal & Naturally supported by multimodal LLMs & Requires appropriate architecture and training \\
Hardware requirement  & Low & High \\
Model scale & Can use extremely large foundation models  & Limited by computational resources \\
Adaptability & Prompts can be modified without retraining & Usually requires retraining \\
Task switching & Easy to adapt to new scientific targets & Requires task-specific training \\
Output & Structured prediction and human-readable text & Only probabilities \\
Speed & Relatively slow; Limited by speed of Internet & Fast after training \\
\hline
\end{tabular}
\caption{Comparison between LLM prompting and traditional machine learning.}
\label{tab:prompting_vs_finetuning}
\end{table*}

\section{Method} \label{sec:Method}
In this section, we describe the workflow of our framework and the procedure used to identify target objects. Our prompt framework is open source on GitHub\footnote{\url{https://github.com/Cywtim/TDE_prompt/tree/master}}. In this section, we introduce the structure of our prompt and its implementation. We first present the overall pipeline for processing WFST data, from candidate selection to final classification. We then provide a detailed description of how the scientific light curves are converted into LLM-readable input files, including the construction of the structured information required by the model. Finally, we describe the prompt design strategy and the format of the structured outputs generated by the LLM. The structure of our prompting project is as follows and we organize the project into four components, configurations (red), scientific modules (brown), prompts (green), and datasets (blue):

\dirtree{%
.1 TDE prompt/.
.2 {\color{red} .env} \DTcomment{environment configuration $\rightarrow$ LLM provider/model name/api-key}.
.2 {\color{red} config.py} \DTcomment{mode configuration $\rightarrow$ prompting mode/few-shot index/local paths}.
.2 {\color{red} index.json} \DTcomment{information about sources}.
.2 {\color{Brown} prompt.py} \DTcomment{feature extraction: light curve $\rightarrow$ analysis.md/cutout.png/lightcurve.png}.
.2 {\color{Brown} classify.py} \DTcomment{LLM classification via API (few-shot + prompt assembly)}.
.2 {\color{Brown} enrich.py }\DTcomment{post-process: append physics context to results}.
.2 {\color{Brown} summary.py} \DTcomment{read-only aggregation of classification results}.
.2 {\color{OliveGreen} prompts}/.
.3 {\color{OliveGreen} system\_v1.txt} \DTcomment{system prompt, version 1}.
.3 {\color{OliveGreen} system\_v2.txt} \DTcomment{system prompt, version 2}.
.3 {\color{OliveGreen} cot.txt} \DTcomment{chain-of-thought reasoning prompt}.
.2 {\color{OliveGreen} templates}/.
.3 {\color{OliveGreen} fewshot.json} \DTcomment{curated in-context exemplar pool}.
.2 {\color{blue} sources}/.
.3 {\color{blue}\{Source ID\}}/.
.4 {\color{blue} analysis.md} \DTcomment{structured prompt text: metadata, features, light-curve, slope, color}.
.4 {\color{blue} lightcurve.png} \DTcomment{plotted light curve, see in Fig. \ref{fig:exmaple}}.
.4 {\color{blue}cutout.png} \DTcomment{sky-survey cutout image (when coordinates available)}.
.2 {\color{blue}results}/.
.3 {\color{blue} \{Source ID\}.json} \DTcomment{source classification output}.
.2 {\color{blue}summary}/.
.3 {\color{blue}all.json} \DTcomment{aggregate statistics (confusion matrix, metrics)}.
}

\subsection{Workflow of WFST Data}

\begin{figure}[!htbp]
    \centering
    \includegraphics[width=0.85\linewidth]{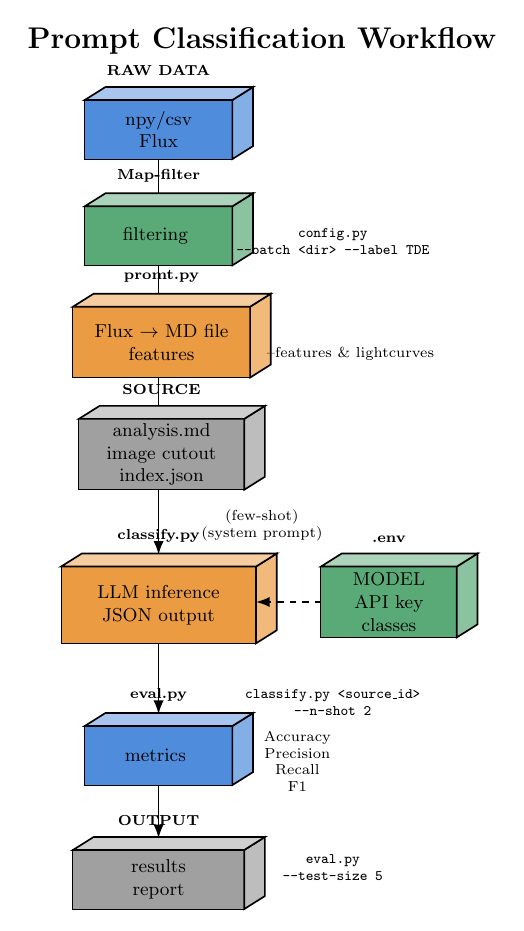}
    \caption{Overview of the prompting pipeline for WFST data.}
    \label{fig:workflow}
\end{figure}

As shown in Fig. \ref{fig:workflow}, the prompting workflow starts with the raw data from the WFST survey, including the time series in the form of $(\mathrm{mjd}, \mathrm{band}, \mathrm{psf\ flux}, \mathrm{psf\ flux\ error})$. The raw dataset also contains the transient position, Gaia separation, and host-galaxy $W_1-W_2$ color. The raw light curves are first passed through the map-filtering process. The map-filtering service is built on the WFST dataset, allowing researchers to explore and retrieve raw data according to their specific scientific interests and selection criteria. The selected light curves are then processed by \textbf{prompt.py}, which converts the raw light-curve data into an \textbf{analysis.md} file and plots a light-curve figure, \textbf{plot.png}. This \textbf{md} file contains not only the complete light curve but also additional information, including color evolution, light-curve trends such as rising, declining, and plateau phases, light-curve derivatives, and data-quality information. This comprehensive representation contains most of the significant information available from the light curves and is designed to enhance the LLM's ability to identify relevant features.

\begin{figure}[htbp]
    \centering
    \begin{subfigure}{\linewidth}
        \centering
        \includegraphics[width=0.5\linewidth]{cutout.png}
    \end{subfigure}
    \hfill
    \begin{subfigure}{\linewidth}
        \centering
        \includegraphics[width=0.85\linewidth]{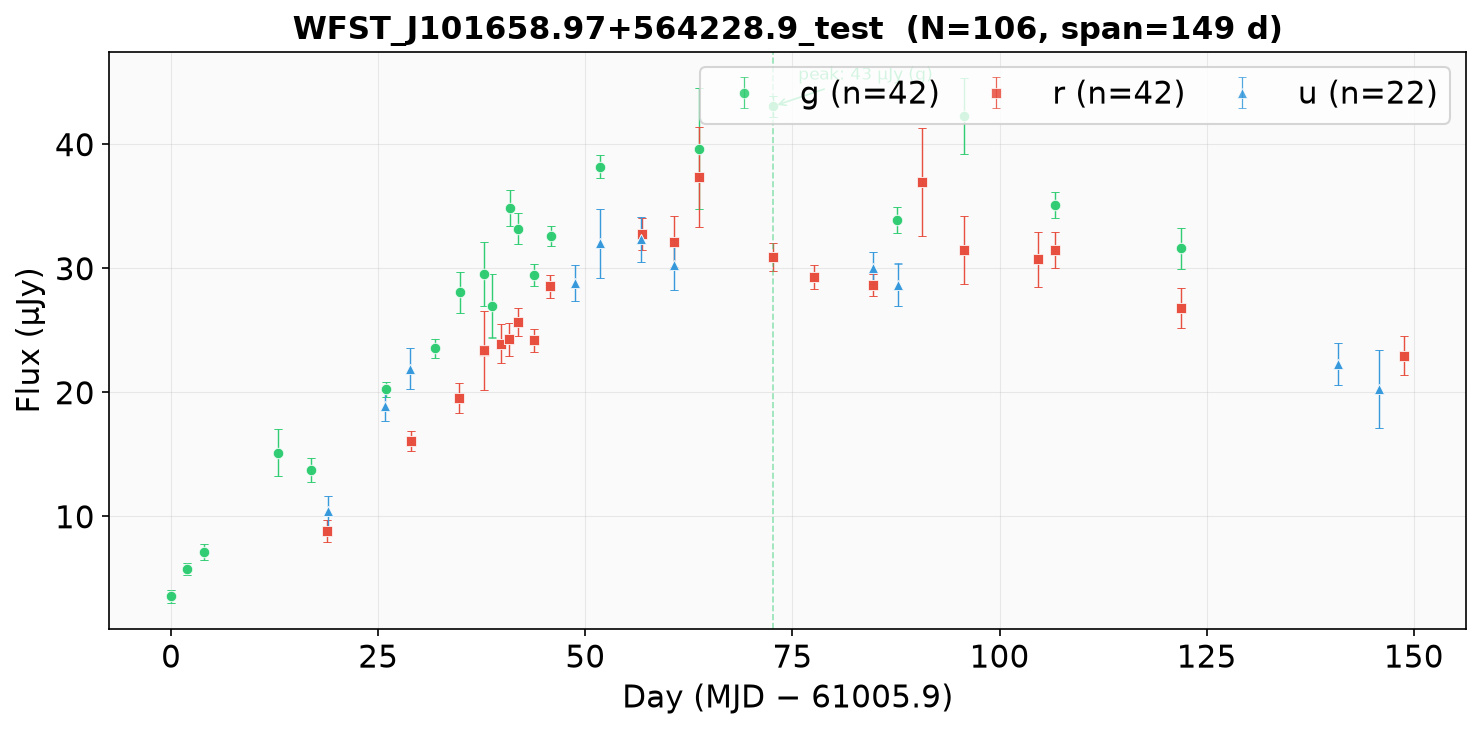}
    \end{subfigure}
    \caption{The upper panel shows the $300\times300$ pixel cutout image, and the lower panel shows the light curve of the same source.}
    \label{fig:exmaple}
\end{figure}

Meanwhile, if the target position falls within the coverage of SDSS \citep{2000AJ....120.1579Y,2009ApJS..182..543A}, the pipeline retrieves a $300\times300$ pixel cutout image, \textbf{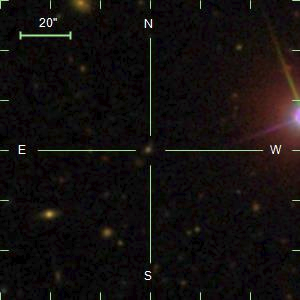}, from \textit{Aladin} \citep{2000A&AS..143...33B}. At the same time, plots of the light curves are generated and saved in the same directory. Fig. \ref{fig:exmaple} shows an example of the generated data products for a WFST source. The upper panel shows the $300\times300$ pixel cutout image, while the lower panel shows the corresponding light curve of the source. 

The pipeline uploads the \textbf{analysis.md}, \textbf{plot.png}, and \textbf{cutout.png} files to \textbf{Qwen-3.8 27B} \citep{2023arXiv230916609B,2025arXiv250509388Q} and generates a \textbf{json} file containing the predicted class and its corresponding confidence score. In contrast to traditional machine-learning methods, the LLM can also provide a textual explanation for its prediction based on the features and images provided as input.

\subsection{The Structure of Prompt}

The LLM prompt-engineering approach differs from traditional machine-learning methods in that it relies on explicitly injected knowledge rather than learning solely from a training dataset. A complete prompt-engineering framework consists of system-prompt criteria, few-shot exemplars, and target-source inputs, including \textbf{md} files and images. By modifying the configuration and prompt rules, users can readily adapt the framework to ``Other" astronomical light curves.

\subsubsection{Structured Analysis Report}
The \textbf{.env} and \textbf{config.py} files define the pipeline's configuration settings, including file paths, model names, and API keys.

The original WFST data consist of time-series measurements in the form of $(\mathrm{mjd}, \mathrm{band}, \mathrm{flux}, \mathrm{flux\ error})$. Directly providing the raw scientific data to an LLM would be inefficient and may make it difficult for the model to extract the relevant physical features. Therefore, we structure the time-series data into a natural-language representation that is more accessible to the LLM. 

There are three main functional scripts in the pipeline. The \textbf{prompt.py} script reads the time-series data from the WFST database and generates an \textbf{md} file at \textbf{source/$\braket{id}$/analysis.md}. This \textbf{md} file contains the source metadata, including the Source ID, Gaia separation, WISE $w_1/w_2/w_1-w_2$, MJD range, total number of data points, peak flux, rise time, decline rate, and cadence, as well as color information, the raw light curve, and the classification protocol. The \textbf{cutout.py} and \textbf{plot.py} scripts generate the \textbf{cutout.png} and \textbf{lightcurve.png} files, respectively, which are saved in \textbf{source/$\braket{id}$}. The pipeline also contains several auxiliary scripts. For example, \textbf{MAD.py} is used to remove the quiescent component of the time series.

\subsubsection{Physics-Informed System Prompt}
The main prompting system consists of five levels: (1) class definitions, (2) physical descriptions, (3) decision logic, (4) score calibration, and (5) the JSON output schema. We list the detailed decision in Tab. \ref{tab:decision}.
Because the \textbf{system\_v2.txt} file contains over 300 lines, we omit an example in the paper for brevity. The complete txt files are available on GitHub.

The most important component is the physical description, which incorporates four main aspects of the available physical information: color, light-curve shape, host-galaxy separation, and WISE infrared color. 

(1) \textbf{Color.} We calculate the colors $g-r$, $u-g$, and $u-r$. For TDEs, we adopt the following color ranges: $g-r \in (-0.6,+0.1)$, $u-g \in (-0.5,+0.4)$, and $u-r \in (-0.9,+0.2)$ \citep{wu2026fainttidaldisruptionevents}. We also consider color evolution. For TDEs, we require the color evolution to show a trend of $\Delta \mathrm{Color}$ not turning red \citep{2021ApJ...908....4V,2023ApJ...955L...6Y}.

(2) \textbf{Light-curve shape.} We consider several characteristic features, including a concave rising phase and a plateau-like phase around the peak. We also use the rise timescale as a classification criterion: a rise duration of $\lesssim 20$~d tends to favour an SN classification, $\gtrsim20$ and $60\lesssim$~d tend to favour a TDE classification \citep{2023ApJ...955L...6Y}. In contrast, a rise duration of $\gtrsim 60$~d is assigned to ``Unsure". 

(3) \textbf{Host-galaxy separation.} We consider two sources of information: the cutout image and the ``Gaia separation'' provided in the \textbf{md} file. A Gaia separation of $\leq 2$~arcsec favours a TDE or AGN classification, whereas a separation of $>2$~arcsec tends to favour an SN classification \citep{2018ApJS..238...15H,2019ApJ...872..198V}.

(4) \textbf{WISE infrared color.} The host WISE infrared color is used to reduce the degeneracy between TDEs and AGNs. We adopt the following criteria: $W_1-W_2\leq0.5$ favours a TDE classification, $0.5<W_1-W_2<0.8$ corresponds to an ``Unsure" classification, and $W_1-W_2\geq0.8$ favours an AGN classification \citep{2012ApJ...753...30S}.

\begin{table}[!hbt]
    \centering
    \begin{tabular}{ll}
    \toprule
    Aspect & Criteria \\
    \midrule
    Color
    & $g-r \in (-0.6,+0.1)$,\\
    &   $u-g \in (-0.5,+0.4)$,\\
    &   $u-r \in (-0.9,+0.2)$ \\
    & bluer evolution or\\
    &  $\Delta\mathrm{Color}$ not turn red \\
    \midrule
    Light-curve shape  & concave rise,\\
                       & plateau-like phase near the peak \\
    Rise duration      & $\lesssim 20$~d $\rightarrow$ SN,\\
                       & $\gtrsim20$ and $\lesssim60$~d $\rightarrow$ TDE, \\
                       & $\gtrsim 60$~d $\rightarrow$ not sure \\
    Decline  &  power-law (TDE) \\
    \midrule
    Host-galaxy separation
    & cutout image \\ 
    &Gaia separation \\
    &\quad $\leq 2$~arcsec $\sim$ TDE or AGN,\\
    & \quad $> 2$~arcsec $\rightarrow$ SN \\
    \midrule
    WISE color
    & $W_1-W_2 \leq 0.5 \rightarrow$ TDE,\\
    & $0.5 < W_1-W_2 < 0.8 \rightarrow$ ``Unsure", \\
    & \quad $W_1-W_2 \geq 0.8 \rightarrow$ AGN \\
    \bottomrule
    \end{tabular}
    \caption{The four-layer decision logic of the prompting framework. The color and Shape-Gate are applied first; sources that pass enter Host separation and WISE color.}
    \label{tab:decision}
\end{table}

Physical criteria are stored in \textbf{prompt/$<$version$>$}. This design allows us to switch between different versions and classification strategies easily. If new methods or physical insights are introduced, the pipeline can also quickly generate and incorporate new \textbf{txt} prompt files.



\subsubsection{Few-shot Exemplar}
Besides physics-informed analysis, a commonly adopted approach is the use of few-shot exemplars \citep{2020NeurIPS..33.1877B, 2020arXiv200108361K, 2023arXiv230213971T}. Although LLMs have strong zero-shot capabilities, introducing representative exemplars is reasonable when dealing with complex scientific classification tasks. We design two modes of few-shot prompting: (1) the default ``textbook" mode, which provides typical examples of each class, and (2) the  ``boundary'' mode, which provides examples representing the boundaries between different classes. Here, we use the default ``textbook" mode as an example.

\begin{figure}
    \centering
    \includegraphics[width=0.85\linewidth]{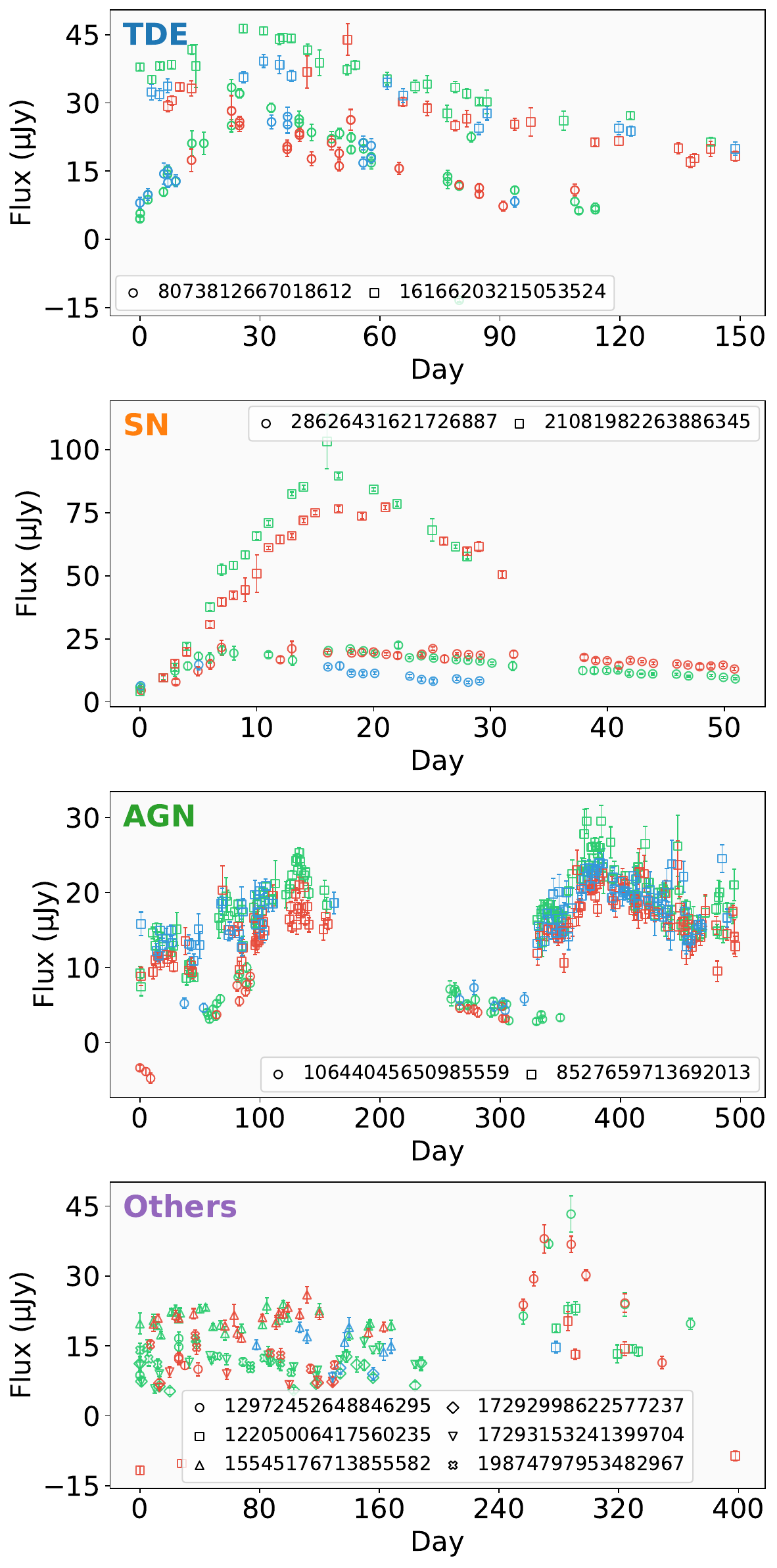}
    \caption{The exemplars of few-shot mode, in which the blue/green/red colors refer to the u/g/r bands and different markers refer to different examples. Each class label appears at the top-left of each panel. }
    \label{fig: exemplar}
\end{figure}

In Fig. \ref{fig: exemplar}, we present the exemplars used in our few-shot mode. The blue, green, and red colors represent the $u$, $g$, and $r$ bands, respectively, while different markers represent different examples. The class label is shown in the top-left corner of each panel.

For example, WFST 8073812667018612 is a typical TDE identified by WFST, showing nearly constant color, $\Delta(g-r) \approx 0$, and a plateau-like feature around the peak lasting approximately 40 days. WFST 28626431621726887 is an SN whose color evolves from blue to red, with a rising timescale of only 15 days. In addition, WFST 8527659713692013 is an AGN. Six additional examples from ``Other" classes are also shown in the bottom panels.

It is also straightforward to replace the templates; we only need to change the source names in \textbf{index.json} and \textbf{exemplar/few-shot.json}.

\subsubsection{Chain-of-Thought}
Instead of the standard prompting mode, we also provide a CoT mode. Chain-of-Thought (CoT) prompting \citep{2022arXiv2201.11903W} enables the model to address complex reasoning tasks through a sequence of intermediate reasoning steps.

In the CoT mode, the prompting system applies a protocol to unlock the advanced reasoning abilities of the LLM. In the standard mode, the model directly outputs a \textbf{JSON} file containing the classification result. The CoT mode is suggested to be activated only for sources initially labelled as ``Unsure". It provides a step-by-step reasoning process that allows astronomers to further examine ambiguous sources. The output generated in the CoT mode additionally contains a ``cot'' prefix.

\begin{figure}
    \centering
    \includegraphics[width=0.85\linewidth]{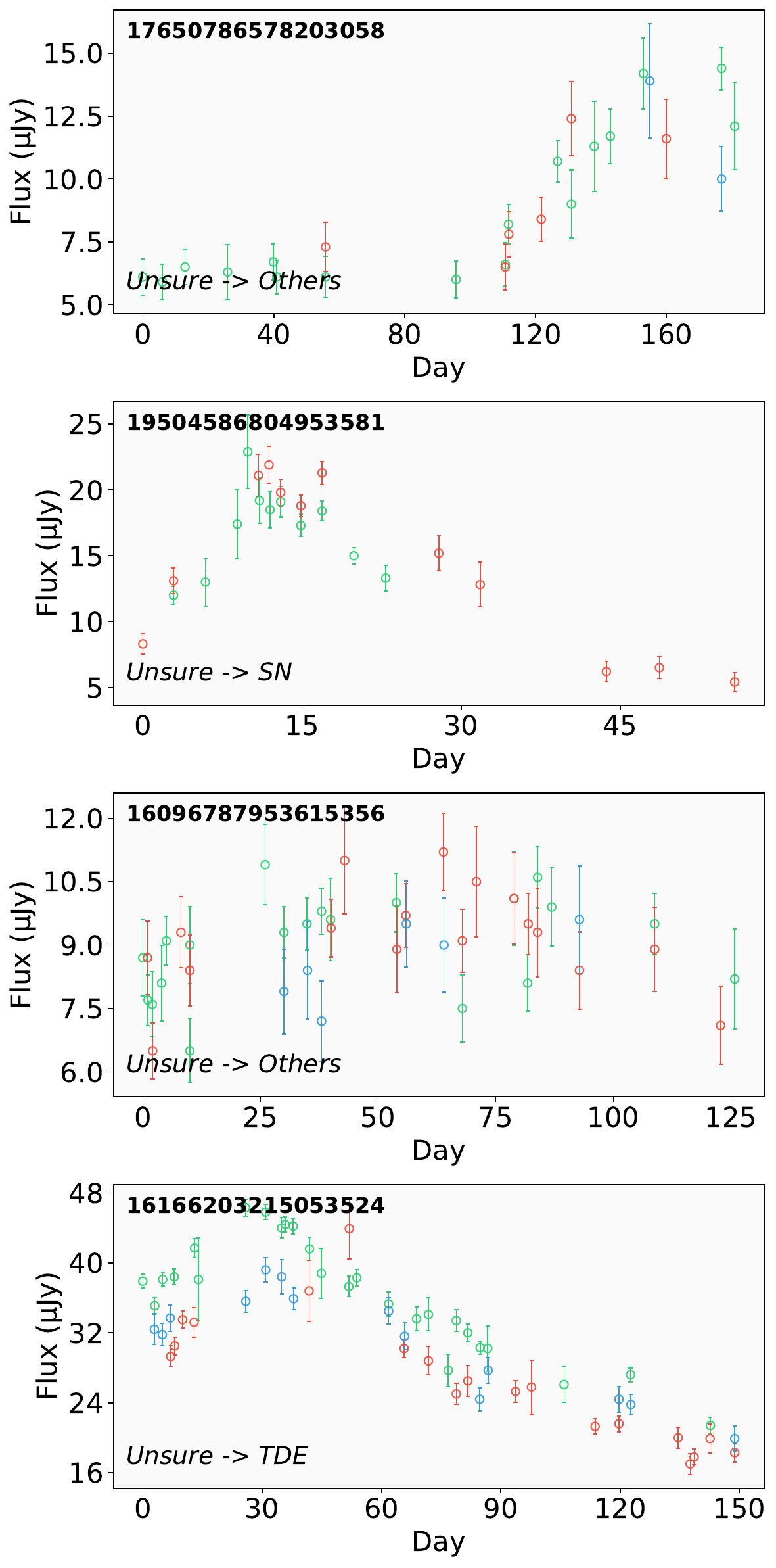}
    \caption{Example light curves of four sources initially labelled ``Unsure" under standard prompting, illustrating different classification outcomes under CoT prompting.}
    \label{fig:cot}
\end{figure}

The four sources initially labelled ``Unsure" in Fig. \ref{fig:cot}  receive the following classifications under CoT prompting:

\begin{itemize}
\item \textbf{WFST 17650786578203058}:``Unsure"$\rightarrow$``Other". This source lacks the entire decline phase of the light curve. Although the source may still be a transient, the model assigns a low confidence to the classification because of the rising slope and the insufficient number of data points for determining the color.

\item \textbf{WFST 19504586804953581}:``Unsure"$\rightarrow$ ``SN". This source is initially ambiguous because of the limited number of data points. In our design, isolated points that are significantly separated from the main light curve are ignored. As shown in the second panel of Fig. \ref{fig:cot}, the points around 30 days are excluded in the standard mode, preventing the model from reliably determining the color evolution. In the CoT mode, however, the LLM identifies a shift toward redder colors at the later stage and consequently classifies the source as an SN.

\item \textbf{WFST 16096787953615356}:``Unsure"$\rightarrow$``Other". This source demonstrates an interesting tendency of the CoT mode, in which the model tends to reduce the number of ``Unsure" classifications by making a more definitive decision based on the available evidence.

\item \textbf{WFST 16166203215053524}:``Unsure"$\rightarrow$ ``TDE". This source provides an example in which an ``Unsure" classification is changed to ``TDE". Initially, the color becomes redder relative to the initial color, leading the model to assign an ``Unsure" classification. However, the final color remains within the typical TDE color range defined in our classification criteria. After applying the CoT protocol, the model therefore classifies the light curve as a TDE. This source is a rare case that was reclassified from ``Unsure" to ``TDE" and subsequently confirmed spectroscopically, so we included it in our template set.
\end{itemize}

\begin{table*}[!hbt]
    \centering
    \caption{Classification results for the ZTF TDE, SN, and AGN samples. 
    The ``Unsure" category is further divided according to the preferred class
    provided by the model. Percentages are calculated with respect to the
    corresponding true-class sample.}
    \label{tab:classification_results}
    \begin{tabular}{l|c|c|c|c|c|c|c}
        \toprule
        & \multicolumn{4}{c|}{Explicit Label}
        & \multicolumn{2}{c|}{Unsure Label} \\
        \hline
        True class
        & TDE & SN & AGN &Others
        & TDE preference &other preference
        & Positive \\
        \midrule
        TDE (38)
        & \textbf{22 (57.9\%)}
        & -
        & 2 (5.3\%)
        & 4 (10.5\%)
        & \textbf{10 (26.3\%)}
        & -
        & 32 (84.2\%) \\
        SN (986)
        & -
        & \textbf{953 (96.7\%)}
        & 3 (0.3\%)
        & 17 (1.7\%)
        & -
        & 13 (1.3\%)
        & 966 (98.0\%) \\

        AGN (40)
        & -
        & -
        & \textbf{36 (90.0\%)}
        & 4 (10.0\%)
        & -
        & -
        & 36 (90.0\%) \\
        \bottomrule
    \end{tabular}
\end{table*}

\subsection{Adding New Criterion}
\label{sec:new method}
To illustrate how additional classification criteria can be incorporated into the prompting framework, we use the pre-transient variability, peak-to-reference magnitude difference, and plateau variability criteria from a recent study of TDE identification. \cite{2026arXiv260728510A} presents a new framework for classifying TDEs via pure light curves, hereafter referred to as the PRF method. The authors demonstrate that TDEs can be classified using a random forest model \citep{2001MachL..45....5B} with several additional criteria: (1) \textbf{Pre-Transient Variability}, which examines whether the source exhibits variability before the transient event; (2) $\Delta m_g = m_{peak,g} - m_{ref,g}$, which measures the change in $g$-band magnitude between the peak and the reference state; and (3) \textbf{Plateau Variability}, which evaluates whether the source remains stable after the transient event.

We incorporate these additional criteria into \textbf{prompt\_v2.txt} compared to \textbf{prompt\_v1.txt}. We discuss the results of this \textbf{prompt\_v2.txt} in Sec. \ref{subsec:ztf} using ZTF data. Our aim is to demonstrate that newly developed classification methods can be readily incorporated into our prompting framework. Therefore, rather than revalidating the new method itself, we directly apply it within our framework to illustrate its flexibility and extensibility. Other classification methods can be integrated similarly, demonstrating the adaptability and scalability of our prompt-engineering approach.

\subsection{Front-end Webpage}
We also develop a front-end website connected to the pipeline. Screenshots of the interface are presented in App. \ref{app:web}. The raw WFST database is not directly accessible through the website. Instead, under a ``Custom" database, users can create collections named according to their preferences, with each collection corresponding to a map-filter introduced above. Users can enter the collection name in the WFST remote field, after which the corresponding map-filter is loaded or updated.

After selecting a map-filter, in Fig. \ref{fig:remote}, users can filter the sources by ``Status'' and ``Label''. The ``Status'' specifies whether a light curve is unlabelled, human-labelled, or labelled by the prompting pipeline. The ``Label'' options correspond to the classification results produced by the LLM. Users can further restrict the results by specifying a score range.

The main panel displays the light curve on the left and source properties, including the Gaia separation and WISE colors, on the right. Buttons below the main panel allow users to manually assign labels, providing a basis for future human-in-the-loop reinforcement learning. The final panel presents the LLM prompting results, including the classification criteria and the corresponding explanations.

\subsection{Timing and Token-Budget}

The execution time varies considerably depending on network conditions, ranging from 3.0 seconds to 2 minutes. The median execution time across different observing days ranges from 4.4 to 13.2 seconds.

In contrast, token consumption is relatively stable, with a median of 41,983 tokens and a mean of 36,204 tokens per run. This computational cost is considered acceptable for scientific applications.

\section{Results} \label{sec:result}
\subsection{ZTF light curves} \label{subsec:ztf}

In this section, we apply the PRF method mentioned in Sec. \ref{sec:new method} to the first version on the ZTF dataset in Tab. \ref{tab:classification_results}. We introduce an ``Unsure'' label for low-confidence classifications, further subdivided according to the preferred class predicted by the model. For consistency, we select sources from the ZTF sample that have at least 20 data points and exhibit a typical cadence of $\sim 2$ days, consistent with the nominal ZTF survey strategy. We use this high-quality sample as a reference set to evaluate the performance of our prompting framework on lower-quality light curves.

{
To assess the relative importance of different types of input to the LLM, we performed a set of experiments using restricted inputs: text only, PNG images only, and combined text+PNG inputs. The text-only mode achieves a TDE recall of 79.49\%, comparable to the text+PNG mode, but misclassifies 20.51\% of AGNs as TDEs. In contrast, the PNG-only mode reduces the AGN misclassification rate to 7.69\%, while the TDE recall drops to 58.97\%. The text-only mode retains more TDEs but also classifies a larger fraction of AGNs as TDEs. The PNG-only mode reduces AGN misclassification at the cost of lower TDE recall.}

\subsubsection{High-quality data}
Among the 38 ZTF TDEs, the LLM correctly identifies 22 sources, while 10 are labelled as ``Unsure". Four TDEs are classified as ``Other", and two as AGNs, leaving six clearly misclassified sources. For each source assigned to the ``Unsure" class, the model also provides a preferred class and its corresponding score. The TDE true-positive rate is taken as the sum of sources explicitly classified as TDE and those labelled ``Unsure" with a TDE preference. All 10 ``Unsure" sources tend toward TDE classification, although with relatively low scores. Under this definition, the TDE classification accuracy increases to $84.2\%$. This result is on the same order as traditional transform-based classification methods, including WFST's TTC model, which achieve an accuracy of approximately $80\%$ \citep{2026ApJ...999..181Z}. In future work, we will combine prompting rules with a transformer fine-tuned model.

\begin{table*}[!hbt]
\centering
\begin{tabular}{l|c|c|c|c|c|c|c}
\toprule
5-cadence
& \multicolumn{4}{c|}{Explicit Label}
& \multicolumn{2}{c|}{Unsure Label} \\
\hline
True class
& TDE & SN & AGN &Others
& TDE preference &other preference
& Positive \\
\midrule
TDE (38)
& \textbf{27 (71.1\%)}
& -
& -
& 7 (18.4\%)
& \textbf{4 (10.5\%)}
& -
& 31 (81.6\%) \\
SN (975)
& 93 (9.5\%)
& \textbf{742 (76.1\%)}
& 1 (0.1\%)
& 75 (7.7\%)
& 50 (5.1\%)
& 14 (1.4\%)
& 756 (77.5\%) \\
AGN (40)
& -
& -
& \textbf{26 (65.0\%)}
& 6 (15.0\%)
& 2 (5.0\%)
& 6 (15.0\%)
& 32 (80.0\%) \\
\bottomrule
\end{tabular}
\caption{Classification results for the ZTF TDE, SN, and AGN samples after
down-sampling to a $5$-day cadence via min-gap resampling. Percentages are calculated as in the table above.}
\label{tab:cadence5}
\end{table*}

The ``Unsure" classification indicates that the model identifies TDE-like features, such as color evolution and the timescales of the rising and declining phases, but finds insufficient evidence for a definitive classification. Thus, these sources retain a TDE tendency while being flagged for further investigation. For example, when a TDE light curve contains only single-band data for the rising or declining phase, the LLM may assign it to the ``Unsure" category while retaining a preference for the TDE class.

For the 986 ZTF SN sources, 953 ($96.7\%$) are correctly classified.
Among the remainder, 3 sources are assigned to the AGN class and 17 to the ``Other" class. 
One notable case is ZTF18acwvcbz, which is labelled as an SN in the reference catalogue but classified as an AGN with high confidence. Other misclassifications, such as ZTF18aceckot and ZTF18adllqhd, are primarily associated with color information. Overall, these results demonstrate that our prompting framework performs well in identifying SN sources.


For the test on AGN sources, among the 40 AGN sources collected, 36 ($90\%$) are correctly classified, while four sources are classified as ``Other". Three of these misclassified sources are rejected by the shape criterion because they exhibit a very short decline phase at the beginning of their light curves. This results from the higher priority assigned to the Shape-Gate criterion than to the WISE-based classification. Consequently, these sources are classified as ``Others" once the short initial decline phase is identified. The remaining misclassified source contains only $g$-band data, which provides insufficient color information and consequently misleads the model.

The imbalanced performance across TDEs ($84.2\%$), SNe ($98\%$), and AGNs ($90\%$) is intentional, as our framework is deliberately designed to be conservative when classifying TDEs through the Shape-Gate and joint-feature criteria. Rather than assigning low-confidence candidates directly to the TDE class, the model preferentially assigns them to ``Unsure" while still tending toward TDE classification. This strategy is designed to reduce false-positive TDE identifications and thereby avoid unnecessary expenditure of spectroscopic resources on SNe and AGNs. Although this conservative strategy may increase the number of false negatives, these candidates can still be identified through subsequent photometric monitoring or follow-up observations.

\subsubsection{Low-quality data}
For consistency, we mask the high-quality data by imposing a minimum observation gap of 5 days in each band and repeat the prompting analysis under identical conditions. Eleven light curves are excluded if either band contains fewer than 15 data points after masking.

The resulting classification statistics for the ZTF TDE, SN, and AGN samples are presented in Tab. \ref{tab:cadence5}, with percentages calculated following the same procedure as in the previous table. The TDE true-positive rate remains comparable to that obtained from the original data, reflecting the strong criteria imposed for assigning the TDE class and the conservative strategy of retaining potential TDE candidates. In contrast, the false-positive of SNe misclassified as TDEs increases substantially, reaching $14.6\%$, while the SN true-positive rate decreases to $77.5\%$.

These results indicate that sparse temporal sampling significantly degrades the reliability of photometric classification. In particular, a cadence of approximately 5 days or longer may substantially increase the contamination of the TDE candidate sample by SNe.

\begin{table*}[!hbt] 
  \centering
  \begin{tabular}{c|c|c|c}
  \hline
  WFST transient name & TNS name & epochs in WFST & find or not  \\ 
    \hline
    251022bmaiq & 2025aapf \citep{2025TNSAN.309....1C} & 75 & \ding{52}  \\ 
    \hline
    251120auqjm  & 2025afvr \citep{2025TNSAN.340....1C}  & 27 & \ding{52} \\
    \hline
    251227bbjzv & 2025aljd \citep{2026TNSAN...7....1C} & 54 & \ding{52} \\
    \hline
    0500blnve & 2025alrm \citep{wu2026fainttidaldisruptionevents}  & 139 & \ding{52}  \\
    \hline
     251021dbmw & 2025amkg \citep{wu2026fainttidaldisruptionevents} & 119 & \ding{52}\\
     \hline
     0537bussd & 2026dmt \citep{2026TNSAN..37....1H} & 5 &  \ding{56}\\
     \hline
     J260318anisf  & 2025dta \citep{2025TNSTR.912....1X} & 8 & \ding{56}\\
     \hline
    J60323bqrsv  & 2026irt \citep{2026TNSCR1793....1H}& 37 &  \ding{52}\\
    \hline
  \end{tabular}
  \caption{Eight spectroscopically confirmed TDEs have been identified within this WUMX sample from Nov. 2025 to May. 2026. The six recovered TDEs contain between 27 and 139 photometric points, providing sufficient temporal information for the model to identify characteristic features in their light curves. The two missed sources, WFST 0537bussd and WFST J260318anisf, contain only 5 and 8 photometric points, respectively.}
  \label{tab:wfst tde}
\end{table*}
\subsection{WFST light curves}

\begin{figure}
    \centering
    \includegraphics[width=0.85\linewidth]{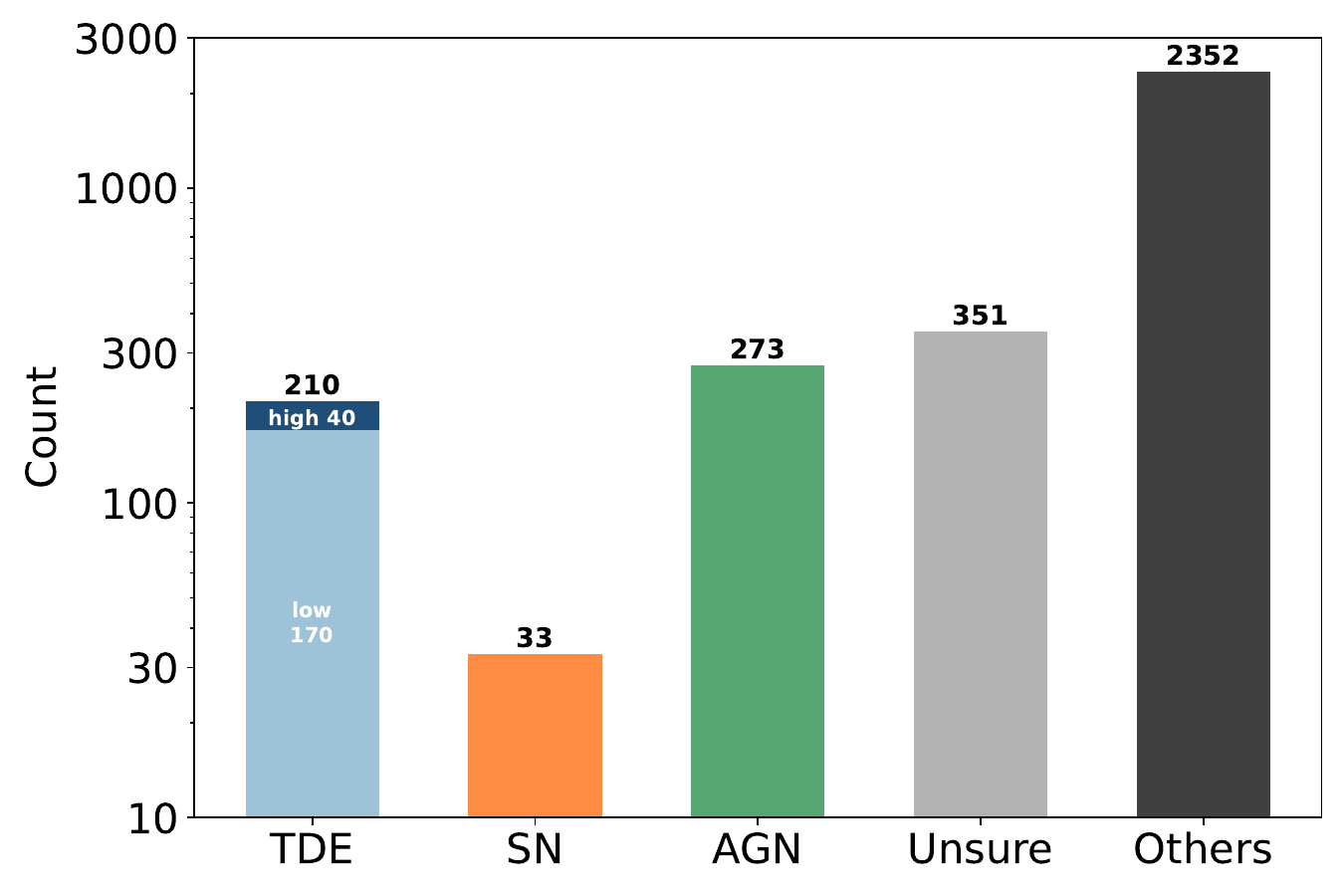}
    \caption{Among the 210 TDE candidates, 170 sources have scores in the range of $0.6$-$0.7$, while 40 sources have scores above $0.7$, indicating higher-confidence predictions. The relatively low fraction of SNe is likely attributable to the initial filtering applied by the WUMX map-filter. The numbers of ``AGN" and ``Unsure" sources are slightly higher than those of TDE candidates, while most sources with less informative light curves have been excluded and therefore do not enter the ``Other" category.}
    \label{fig:wfst}
\end{figure}


{ 
Using WFST data, each researcher adopts different map-filtering criteria. We refer to the sample selected by our team member Mingxin Wu as WUMX \citep{wu2026fainttidaldisruptionevents}. Unlike simpler methods that require only recent brightening across all bands, WUMX applies stricter criteria based on photometric trends ($>$70\% consistency) and optical/infrared color cuts. Since the filtering method is not the focus of this paper, we do not discuss its details here.
}

The sample contains 3219 sources, from which we select 210 TDE-like candidates and 80 TDE-tendency in the ``Unsure" class. The LLM assigns each candidate a score to quantify classification confidence. As shown in Fig. \ref{fig:wfst}, among the 210 TDE candidates, 170 sources have scores in the range of $0.6$-$0.7$, while 40 sources have scores above $0.7$, indicating higher-confidence predictions. The relatively low fraction of SNe is likely attributable to the initial filtering applied by the WUMX map-filter. The numbers of ``AGN" and ``Unsure" sources are slightly higher than those of TDE candidates, while most sources with less informative light curves have been excluded and therefore do not enter the ``Other" category.

According to Tab. \ref{tab:wfst tde}, eight spectroscopically confirmed TDEs have been identified within the WUMX map-filter from Nov. 2025 to May. 2026 \citep{wu2026fainttidaldisruptionevents}. Our pipeline successfully recovers six of these eight sources, corresponding to a recovery rate of $75\%$. The six recovered TDEs contain between 27 and 139 photometric points, providing sufficient temporal information for the model to identify characteristic features in their light curves. The two missed sources, WFST 0537bussd and WFST J260318anisf, contain only 5 and 8 photometric points, respectively. The sparse light curves make it difficult to reliably identify the characteristic features of TDEs. This result indicates that the completeness of the light curves remains an important limitation of the current pipeline.

Nevertheless, the discovery of six out of eight spectroscopically confirmed TDEs demonstrates that our pipeline can effectively cover real TDEs as long as it contains more than 27 epochs and is filtered by the WUMX map-filter, while also providing a confidence score for further follow-up. By adopting a more stringent score threshold, the number of candidates can be further limited, allowing limited follow-up resources to be concentrated on the most promising TDE candidates.

\section{Conclusion and prospective} \label{sec:conclusion}

In this work, we establish a prompting-based pipeline for identifying TDE candidates from WFST photometric map-filters. The pipeline retrieves WFST light curves and associated source information, including sky position, Gaia separation, and WISE colors, and converts these data into three LLM-readable resources: \textbf{analysis.md}, \textbf{cutout.png}, and \textbf{lightcurve.png}. By combining these multimodal inputs, including $u/g/r$-band light curves, WISE colors, Gaia separation, and image cutouts, the LLM performs the classification and returns a structured \textbf{json} output containing the predicted class, confidence score, and classification rationale.

We evaluate the pipeline using both ZTF and WFST data. For the ZTF sample, we select approximately 1,000 sources from TDE, SN, and AGN populations, with the classification results presented in Tab. \ref{tab:classification_results}. The results demonstrate that the prompting framework can effectively distinguish TDEs from SNe and AGNs based on their photometric properties. For the WFST data, we apply the pipeline to the WUMX map-filter, where 2929 sources are excluded, and 210 TDE candidates are identified. Among the eight spectroscopically confirmed TDEs in this sample in Tab. \ref{tab:wfst tde}, six of them are successfully recovered as TDE candidates, while the ``Other" two contain fewer than 10 photometric epochs, highlighting the importance of sufficient temporal coverage for reliable classification.

Finally, we develop a web-based interface integrated with the pipeline, providing convenient access to the classification results and enabling users to manually label sources. This interface provides a foundation for future human-in-the-loop applications and the construction of labelled WFST datasets for TDE classification.

For future development, we plan to combine LLM-based prompting with the fine-tuning of smaller language models, such as models with approximately 1B parameters. The fine-tuned models can be trained on the labelled data generated by the current prompting pipeline, with an emphasis on learning the physical features relevant to TDE classification. This approach may reduce the computational and token costs associated with repeatedly querying large LLMs while retaining the physical knowledge incorporated through the prompting framework. We will also investigate the use of more capable LLMs to further improve classification performance. Currently, the default model in our pipeline is \textbf{Qwen-3.8 27B}; evaluating more advanced models may provide additional improvements in classification accuracy and robustness.

\begin{acknowledgments}
{
We thank the anonymous referee for the valuable comments, which have improved the manuscript.
}
The Wide Field Survey Telescope (WFST) is a joint facility of the University of Science and Technology of China and Purple Mountain Observatory. We appreciate the members of the WFST operation and maintenance team for their
support.
This work is supported by the National Key Research and Development Program of China (2023YFA1608100), the Strategic Priority Research Program of the Chinese Academy of Sciences (XDB0550200), the National Natural Science Foundation of China (grants 12522303,12393814). The authors appreciate the support of the Cyrus Chun Ying Tang Foundations. 
This research was also supported by the AI infrastructure provided by the Supercomputing Centre of USTC.

\software{\texttt{astropy} \citep{2013A&A...558A..33A}, \texttt{torch}\citep{2019arXiv191201703P}, \texttt{transformers}\citep{2019arXiv191003771W}, \texttt{numpy}\citep{2011CSE....13b..22V}}

\end{acknowledgments}





%
\facilities{WFST,ZTF}



\appendix

\section{Website pages}
\label{app:web}

\begin{figure}[!hbt]
    \centering
    \includegraphics[width=0.85\linewidth]{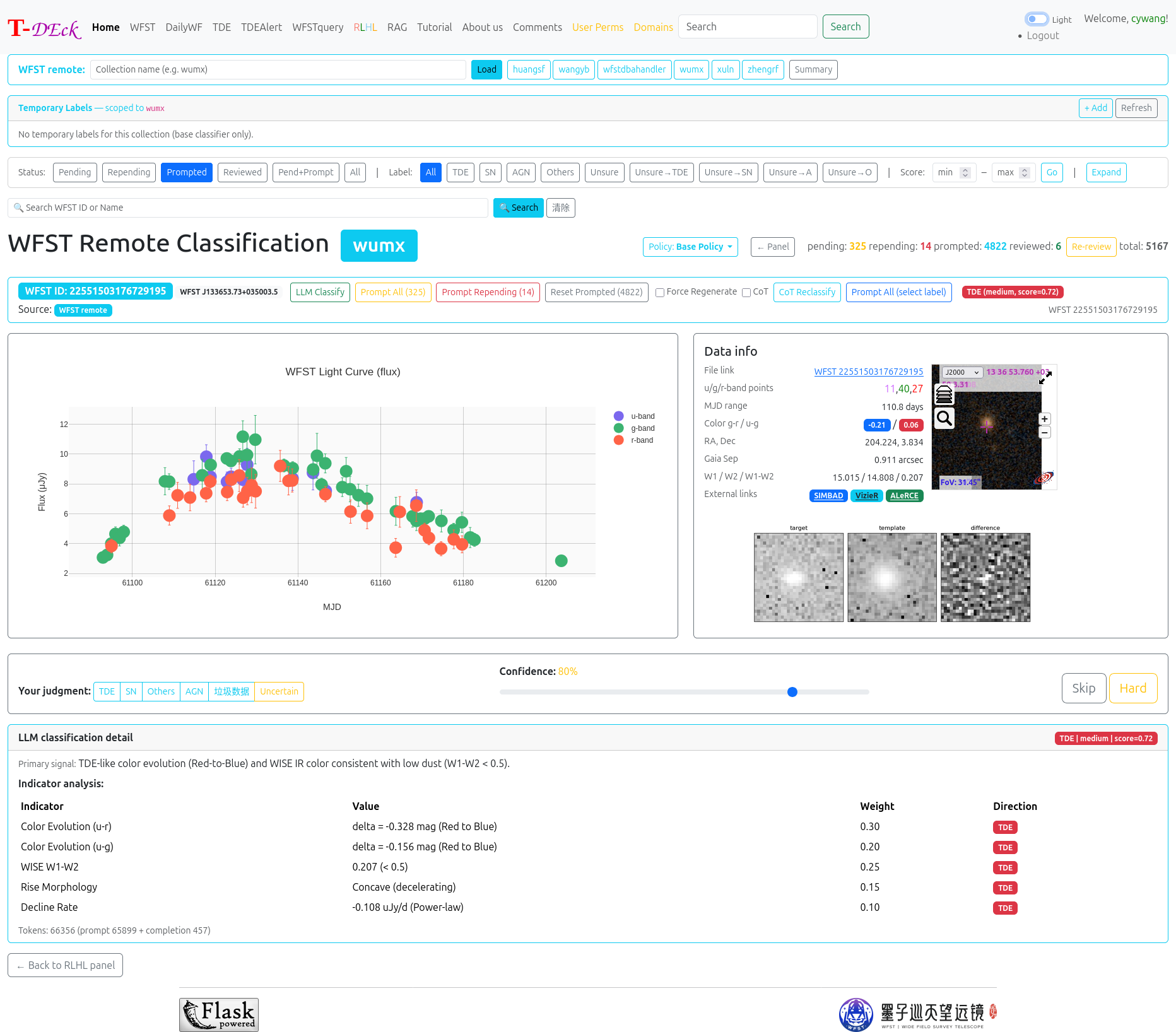}
    \caption{The web interface is divided into four panels from top to bottom: the menu bar, observation information, human labelling, and prompting results.}
    \label{fig:remote}
\end{figure}

The pipeline is integrated with a web interface developed using  \textbf{Flask} \citep{flask2024}. As shown in Fig. \ref{fig:remote}, the web interface serves two primary purposes: (1) to connect the front end to the prompting pipeline, enabling rapid identification and removal of sources unlikely to be TDEs; and (2) to provide an interface for users to manually label sources, providing a foundation for future human-in-the-loop reinforcement learning.

The web interface is divided into four panels from top to bottom: the menu bar, observation information, human labelling, and prompting results.

The menu bar displays the collection and source names. The ``LLM classify''  button invokes the prompting backend to generate the classification result for the current source. The ``Prompt All'' button applies the prompting pipeline to all unprompted sources in the selected map-filter.

The observation panel displays the light curve and basic source information. All information presented in this panel is provided as input to the prompting pipeline, including the light curves, Gaia separation, WISE colors, and difference images.

\begin{figure}
    \centering
    \includegraphics[width=0.85\linewidth]{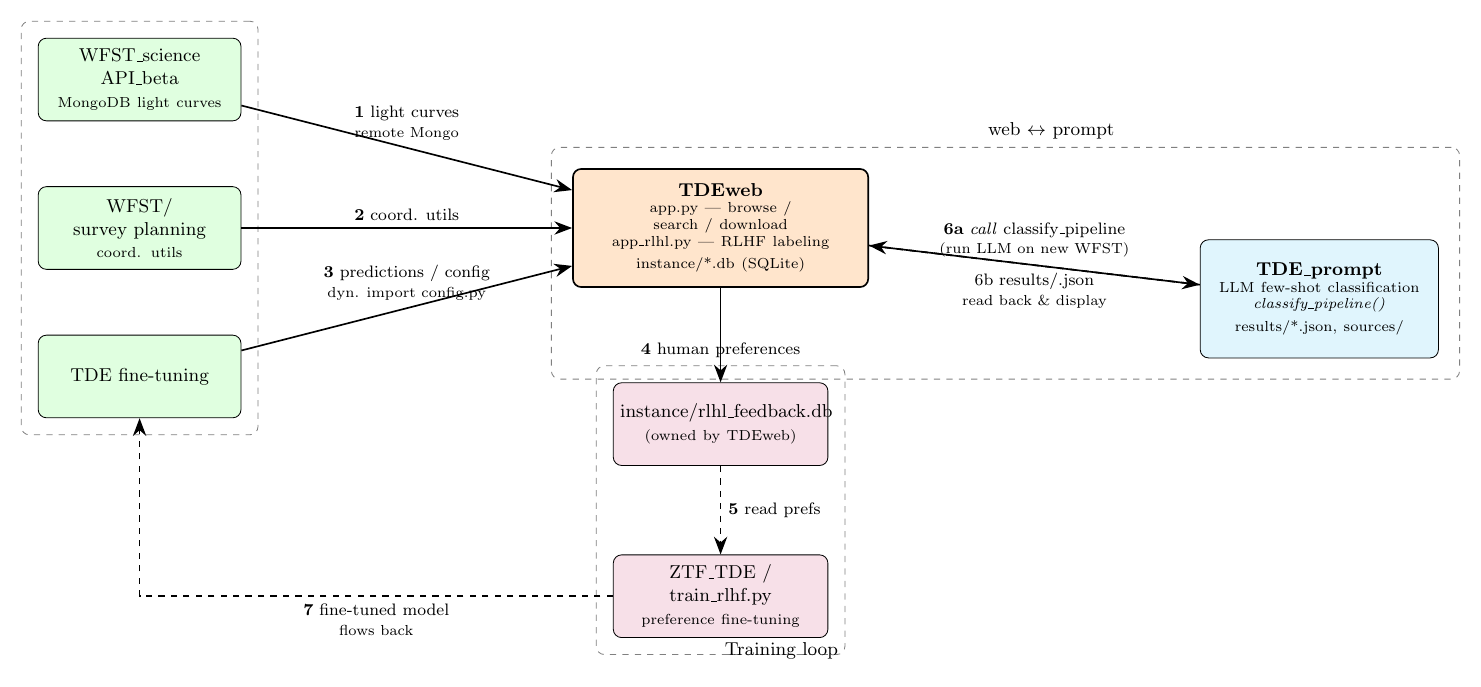}
    \caption{The overall framework of the project, including the prompting pipeline, fine-tuning, and the front-end web interface.}
    \label{fig:TDeck}
\end{figure}

The human-labelling panel is designed for future applications. Users can manually label WFST sources, with particular emphasis on the $u$-band observations available in WFST but not in ZTF. As the number of labelled sources increases, these data can provide a valuable resource for developing machine-learning models for TDE classification. To improve labelling efficiency, we also provide batch labelling functionality allowing users to label multiple sources on the same page. The overall framework of the project, including the prompting pipeline, fine-tuning, and the front-end web interface, is illustrated in Fig. \ref{fig:TDeck}.

Finally, the prompting-results panel displays the LLM classification results discussed in the main body of this paper. Unlike conventional machine-learning models, which typically return a classification probability or score for each class, our prompting framework additionally provides a textual explanation of the classification result and the criteria used to reach it.

\bibliography{sample701}{}

@ARTICLE{2026ApJ..1004L..10Z,
       author = {{Zhu}, Jiazheng and {Xu}, Zelin and {Jiang}, Ning and {Jiang}, Ji-an and {Wang}, Tinggui and {Yao}, Yuhan and {Chornock}, Ryan and {Hammerstein}, Erica and {Wang}, Yibo and {Cai}, Min-Xuan and et al.},
        title = "{Discovery of a Featureless Tidal Disruption Event at z {\ensuremath{\sim}} 1 with the Wide Field Survey Telescope}",
      journal = {\apjl},
         year = 2026,
        month = jun,
       volume = {1004},
       number = {1},
          eid = {L10},
        pages = {L10},
          doi = {10.3847/2041-8213/ae710d},
archivePrefix = {arXiv},
       eprint = {2605.21950},
 primaryClass = {astro-ph.HE},
       adsurl = {https://ui.adsabs.harvard.edu/abs/2026ApJ..1004L..10Z}
}

@ARTICLE{2021SSRv..217...54Z,
       author = {{Zabludoff}, Ann and {Arcavi}, Iair and {LaMassa}, Stephanie and {Perets}, Hagai B. and {Trakhtenbrot}, Benny and {Zauderer}, B. Ashley and {Auchettl}, Katie and {Dai}, Jane L. and {French}, K. Decker and {Hung}, Tiara and et al.},
        title = "{Distinguishing Tidal Disruption Events from Impostors}",
      journal = {\ssr},
         year = 2021,
        month = jun,
       volume = {217},
       number = {4},
          eid = {54},
        pages = {54},
          doi = {10.1007/s11214-021-00829-4},
archivePrefix = {arXiv},
       eprint = {2103.12150},
 primaryClass = {astro-ph.HE},
       adsurl = {https://ui.adsabs.harvard.edu/abs/2021SSRv..217...54Z}
}

@ARTICLE{2023ApJ...942....9H,
       author = {{Hammerstein}, Erica and {van Velzen}, Sjoert and {Gezari}, Suvi and {Cenko}, S. Bradley and {Yao}, Yuhan and {Ward}, Charlotte and {Frederick}, Sara and {Villanueva}, Natalia and {Somalwar}, Jean J. and {Graham}, Matthew J. and et al.},
        title = "{The Final Season Reimagined: 30 Tidal Disruption Events from the ZTF-I Survey}",
      journal = {\apj},
         year = 2023,
        month = jan,
       volume = {942},
       number = {1},
          eid = {9},
        pages = {9},
          doi = {10.3847/1538-4357/aca283},
archivePrefix = {arXiv},
       eprint = {2203.01461},
 primaryClass = {astro-ph.HE},
       adsurl = {https://ui.adsabs.harvard.edu/abs/2023ApJ...942....9H}
}

@ARTICLE{2021ApJ...908....4V,
       author = {{van Velzen}, Sjoert and {Gezari}, Suvi and {Hammerstein}, Erica and {Roth}, Nathaniel and {Frederick}, Sara and {Ward}, Charlotte and {Hung}, Tiara and {Cenko}, S. Bradley and {Stein}, Robert and {Perley}, Daniel A. and et al.},
        title = "{Seventeen Tidal Disruption Events from the First Half of ZTF Survey Observations: Entering a New Era of Population Studies}",
      journal = {\apj},
         year = 2021,
        month = feb,
       volume = {908},
       number = {1},
          eid = {4},
        pages = {4},
          doi = {10.3847/1538-4357/abc258},
archivePrefix = {arXiv},
       eprint = {2001.01409},
 primaryClass = {astro-ph.HE},
       adsurl = {https://ui.adsabs.harvard.edu/abs/2021ApJ...908....4V}
}

@ARTICLE{2021ARA&A..59...21G,
       author = {{Gezari}, Suvi},
        title = "{Tidal Disruption Events}",
      journal = {\araa},
         year = 2021,
        month = sep,
       volume = {59},
        pages = {21-58},
          doi = {10.1146/annurev-astro-111720-030029},
archivePrefix = {arXiv},
       eprint = {2104.14580},
 primaryClass = {astro-ph.HE},
       adsurl = {https://ui.adsabs.harvard.edu/abs/2021ARA&A..59...21G}
}

@ARTICLE{1988Natur.333..523R,
       author = {{Rees}, Martin J.},
        title = "{Tidal disruption of stars by black holes of {}10$^{6}$-{}10$^{8}$ solar masses in nearby galaxies}",
      journal = {\nat},
         year = 1988,
        month = jun,
       volume = {333},
       number = {6173},
        pages = {523-528},
          doi = {10.1038/333523a0},
       adsurl = {https://ui.adsabs.harvard.edu/abs/1988Natur.333..523R}
}

@ARTICLE{2019PASP..131a8002B,
       author = {{Bellm}, Eric C. and others},
        title = "{The Zwicky Transient Facility: System Overview, Performance, and First Results}",
      journal = {\pasp},
         year = 2019,
        month = jan,
       volume = {131},
       number = {995},
          eid = {018002},
        pages = {018002},
          doi = {10.1088/1538-3873/aaecbe},
archivePrefix = {arXiv},
       eprint = {1902.01932},
 primaryClass = {astro-ph.IM},
       adsurl = {https://ui.adsabs.harvard.edu/abs/2019PASP..131a8002B}
}

@ARTICLE{2019PASP..131g8001G,
       author = {{Graham}, Matthew J. and others},
        title = "{The Zwicky Transient Facility: Science Objectives}",
      journal = {\pasp},
         year = 2019,
        month = jul,
       volume = {131},
       number = {1001},
          eid = {078001},
        pages = {078001},
          doi = {10.1088/1538-3873/ab006c},
archivePrefix = {arXiv},
       eprint = {1902.01945},
 primaryClass = {astro-ph.IM},
       adsurl = {https://ui.adsabs.harvard.edu/abs/2019PASP..131g8001G}
}

@ARTICLE{2018AJ....156..241T,
       author = {{Tonry}, J.~L. and others},
        title = "{ATLAS: A High-cadence All-sky Survey System}",
      journal = {\aj},
         year = 2018,
        month = nov,
       volume = {156},
       number = {6},
          eid = {241},
        pages = {241},
          doi = {10.3847/1538-3881/aae386},
archivePrefix = {arXiv},
       eprint = {1802.00879},
 primaryClass = {astro-ph.IM},
       adsurl = {https://ui.adsabs.harvard.edu/abs/2018AJ....156..241T}
}

@ARTICLE{2016arXiv161205560C,
       author = {{Chambers}, K.~C. and others},
        title = "{The Pan-STARRS1 Surveys}",
      journal = {arXiv e-prints},
         year = 2016,
        month = dec,
          eid = {arXiv:1612.05560},
        pages = {arXiv:1612.05560},
archivePrefix = {arXiv},
       eprint = {1612.05560},
 primaryClass = {astro-ph.IM},
       adsurl = {https://ui.adsabs.harvard.edu/abs/2016arXiv161205560C}
}

@ARTICLE{2020ApJS..251....7F,
       author = {{Flewelling}, H.~A. and others},
        title = "{The Pan-STARRS1 Database and Data Products}",
      journal = {\apjs},
         year = 2020,
        month = nov,
       volume = {251},
       number = {1},
          eid = {7},
        pages = {7},
          doi = {10.3847/1538-4365/abb82d},
       adsurl = {https://ui.adsabs.harvard.edu/abs/2020ApJS..251....7F}
}

@ARTICLE{2017PASP..129j4502K,
       author = {{Kochanek}, C.~S. and others},
        title = "{The All-Sky Automated Survey for Supernovae (ASAS-SN) Light Curve Server v1.0}",
      journal = {\pasp},
         year = 2017,
       volume = {129},
          eid = {104502},
        pages = {104502},
          doi = {10.1088/1538-3873/aa80d9},
       adsurl = {https://ui.adsabs.harvard.edu/abs/2017PASP..129j4502K}
}

@ARTICLE{2019ApJ...873..111I,
       author = {{Ivezi{\'c}}, {\v Z}. and {Kahn}, S.~M. and {Tyson}, J.~A. and
                 {Abel}, B. and {Acosta}, E. and {Allsman}, R. and
                 {Alonso}, D. and {AlSayyad}, Y. and {Anderson}, S.~F. and
                 {Andrew}, J. and et al.},
        title = "{LSST: From Science Drivers to Reference Design and Anticipated Data Products}",
      journal = {\apj},
         year = 2019,
        month = mar,
       volume = {873},
       number = {2},
          eid = {111},
        pages = {111},
          doi = {10.3847/1538-4357/ab042c},
archivePrefix = {arXiv},
       eprint = {0805.2366},
 primaryClass = {astro-ph.IM},
       adsurl = {https://ui.adsabs.harvard.edu/abs/2019ApJ...873..111I}
}

@ARTICLE{2023SCPMA..6619512W,
       author = {{Wang}, Tinggui and {Liu}, Guilin and {Cai}, Zhenyi and 
                 {Geng}, Jinjun and {Fang}, Min and {He}, Haoning and 
                 {Jiang}, Ji-an and {Jiang}, Ning and {Kong}, Xu and 
                 {Li}, Bin and {Li}, Ye and {Luo}, Wentao and 
                 {Pan}, Zhizheng and {Wu}, Xuefeng and {Yang}, Ji and 
                 {Yu}, Jiming and {Zheng}, Xianzhong and {Zhu}, Qingfeng and
                 {Cai}, Yi-Fu and {Chen}, Yuanyuan and {Chen}, Zhiwei and
                 {Dai}, Zigao and {Fan}, Lulu and {Fan}, Yizhong and
                 {Fang}, Wenjuan and {He}, Zhicheng and {Hu}, Lei and
                 {Hu}, Maokai and {Jin}, Zhiping and {Jiang}, Zhibo and
                 {Li}, Guoliang and {Li}, Fan and {Li}, Xuzhi and
                 {Liang}, Runduo and {Lin}, Zheyu and {Liu}, Zhengyan and
                 {Liu}, Zhenbo and {Liu}, Wei and {Liu}, Yao and
                 {Lou}, Zheng and {Qu}, Han and {Sheng}, Zhenfeng and
                 {Shi}, Jianchun and {Shu}, Yiping and {Su}, Zhenbo and
                 {Sun}, Tianrui and {Wang}, Hongchi and {Wang}, Huiyuan and
                 {Wang}, Junxian and {Wang}, Jian and {Wei}, Daming and
                 {Wei}, Junjie and {Xue}, Yongquan and {Yan}, Jingzhi and
                 {Yang}, Chao and {Yuan}, Ye and {Yuan}, Yefei and
                 {Zhang}, Hongxin and {Zhang}, Miaomiao and {Zhao}, Haibin and
                 {Zhao}, Wen},
        title = "{Science with the 2.5-meter Wide Field Survey Telescope (WFST)}",
      journal = {Science China Physics, Mechanics, and Astronomy},
         year = 2023,
        month = oct,
       volume = {66},
       number = {10},
          eid = {109512},
        pages = {109512},
          doi = {10.1007/s11433-023-2197-5},
archivePrefix = {arXiv},
       eprint = {2306.07590},
 primaryClass = {astro-ph.IM},
       adsurl = {https://ui.adsabs.harvard.edu/abs/2023SCPMA..6619512W}
}

@ARTICLE{2024RAA....24a5003C,
       author = {{Chen}, Yan-Peng and {Jiang}, Ji-An and {Luo}, Wen-Tao and
                 {Zheng}, Xian-Zhong and {Fang}, Min and {Yang}, Chao and
                 {Hong}, Yuan-Yu and {L{\"u}}, Zong-Fei},
        title = "{Basic Survey Scheduling for the Wide Field Survey Telescope (WFST)}",
      journal = {Research in Astronomy and Astrophysics},
         year = 2024,
        volume = {24},
       number = {1},
          eid = {015003},
        pages = {015003},
          doi = {10.1088/1674-4527/ad07cd},
       adsurl = {https://ui.adsabs.harvard.edu/abs/2024RAA....24a5003C}
}

@ARTICLE{2022MNRAS.513.2422L,
       author = {{Lin}, Zheyu and {Jiang}, Ning and {Kong}, Xu},
        title = "{The prospects of finding tidal disruption events with 2.5-metre Wide-Field Survey Telescope based on mock observations}",
      journal = {\mnras},
         year = 2022,
        month = jun,
       volume = {513},
       number = {2},
        pages = {2422-2436},
          doi = {10.1093/mnras/stac946},
       adsurl = {https://ui.adsabs.harvard.edu/abs/2022MNRAS.513.2422L}
}

@ARTICLE{2024ApJ...965L..14S,
       author = {{Stein}, Robert and {Mahabal}, Ashish and {Reusch}, Simeon and
                 {Graham}, Matthew and {Kasliwal}, Mansi M. and
                 {Kowalski}, Marek and {Gezari}, Suvi and
                 {Hammerstein}, Erica and {Nakoneczny}, Szymon J. and
                 {Nicholl}, Matt and {van Velzen}, Sjoert and
                 {Yao}, Yuhan and {Laher}, Russ R. and
                 {Rusholme}, Ben},
        title = "{tdescore: An Accurate Photometric Classifier for Tidal Disruption Events}",
      journal = {\apjl},
         year = 2024,
        month = apr,
       volume = {965},
       number = {2},
          eid = {L14},
        pages = {L14},
          doi = {10.3847/2041-8213/ad3337},
archivePrefix = {arXiv},
       eprint = {2312.00139},
 primaryClass = {astro-ph.HE},
       adsurl = {https://ui.adsabs.harvard.edu/abs/2024ApJ...965L..14S}
}

@ARTICLE{2019PASP..131k8002M,
       author = {{Muthukrishna}, Daniel and {Narayan}, Gautham and
                 {Ressler}, Sean and {Kasen}, Daniel},
        title = "{RAPID: Early Classification of Explosive Transients Using Deep Learning}",
      journal = {Publications of the Astronomical Society of the Pacific},
         year = 2019,
       volume = {131},
       number = {1004},
        pages = {118002},
          doi = {10.1088/1538-3873/ab1609},
       adsurl = {https://ui.adsabs.harvard.edu/abs/2019PASP..131k8002M}
}

@ARTICLE{2019AJ....158..257B,
       author = {{Boone}, Kyle},
        title = "{The Impact of Deep Learning on Astronomical Time Series Classification}",
      journal = {\aj},
         year = 2019,
       volume = {158},
       number = {6},
          eid = {257},
        pages = {257},
          doi = {10.3847/1538-3881/ab5182},
       adsurl = {https://ui.adsabs.harvard.edu/abs/2019AJ....158..257B}
}

@ARTICLE{2022arXiv2201.11903W,
       author = {{Wei}, Jason and {Wang}, Xuezhi and {Schuurmans}, Dale and
                 {Bosma}, Maarten and {Ichter}, Brian and
                 {Xia}, Fei and {Chi}, Ed and {Le}, Quoc V. and
                 {Zhou}, Denny},
        title = "{Chain-of-Thought Prompting Elicits Reasoning in Large Language Models}",
      journal = {arXiv e-prints},
         year = 2022,
        month = jan,
          eid = {arXiv:2201.11903},
archivePrefix = {arXiv},
       eprint = {2201.11903},
 primaryClass = {cs.CL}
}

@ARTICLE{2025NatAs...9.1869S,
       author = {{Stoppa}, Fiorenzo and {Bulmus}, Turan and {Bloemen}, Steven and
                 {Smartt}, Stephen J. and {Groot}, Paul J. and
                 {Vreeswijk}, Paul and {Smith}, Ken W.},
        title = "{Textual interpretation of transient image classifications from large language models}",
      journal = {Nature Astronomy},
         year = 2025,
        month = dec,
       volume = {9},
        pages = {1869-1878},
          doi = {10.1038/s41550-025-02670-z},
       adsurl = {https://ui.adsabs.harvard.edu/abs/2025NatAs...9.1869S}
}

@ARTICLE{2022arXiv220311171W,
       author = {{Wang}, Xuezhi and {Wei}, Jason and {Schuurmans}, Dale and
                 {Le}, Quoc V. and {Chi}, Ed H. and {Narang}, Sharan and
                 {Chowdhery}, Aakanksha and {Zhou}, Denny},
        title = "{Self-Consistency Improves Chain of Thought Reasoning in Language Models}",
      journal = {arXiv e-prints},
         year = 2022,
        month = mar,
          eid = {arXiv:2203.11171},
archivePrefix = {arXiv},
       eprint = {2203.11171},
 primaryClass = {cs.CL},
       adsurl = {https://ui.adsabs.harvard.edu/abs/2022arXiv220311171W}
}

@ARTICLE{2022arXiv220511943K,
       author = {{Kojima}, Takeshi and {Gu}, Shixiang Shane and
                 {Reid}, Machel and {Matsuo}, Yutaka and
                 {Iwasawa}, Yusuke},
        title = "{Large Language Models are Zero-Shot Reasoners}",
      journal = {arXiv e-prints},
         year = 2022,
        month = may,
          eid = {arXiv:2205.11916},
archivePrefix = {arXiv},
       eprint = {2205.11916},
 primaryClass = {cs.CL},
       adsurl = {https://ui.adsabs.harvard.edu/abs/2022arXiv220511943K}
}

@INPROCEEDINGS{2020NeurIPS..33.1877B,
       author = {{Brown}, Tom B. and {Mann}, Benjamin and {Ryder}, Nick and
                 {Subbiah}, Melanie and {Kaplan}, Jared D. and
                 {Dhariwal}, Prafulla and {Neelakantan}, Arvind and
                 {Shyam}, Pranav and {Sastry}, Girish and
                 {Askell}, Amanda and {Agarwal}, Sandhini and
                 {Herbert-Voss}, Ariel and {Krueger}, Gretchen and
                 {Henighan}, Tom and {Child}, Rewon and
                 {Ramesh}, Aditya and {Ziegler}, Daniel M. and
                 {Wu}, Jeffrey and {Winter}, Clemens and
                 {Hesse}, Christopher and {Chen}, Mark and
                 {Sigler}, Eric and {Litwin}, Mateusz and
                 {Gray}, Scott and {Chess}, Benjamin and
                 {Clark}, Jack and {Berner}, Christopher and
                 {McCandlish}, Sam and {Radford}, Alec and
                 {Sutskever}, Ilya and {Amodei}, Dario},
        title = "{Language Models are Few-Shot Learners}",
     booktitle = {Advances in Neural Information Processing Systems},
         year = 2020,
       volume = {33},
        pages = {1877-1901},
       adsurl = {https://ui.adsabs.harvard.edu/abs/2020NeurIPS..33.1877B}
}

@ARTICLE{2000AJ....120.1579Y,
       author = {{York}, Donald G. and {Adelman}, Jeffrey and
                 {Anderson}, John E. and {Anderson}, Scott F. and
                 {Annis}, James and {Bahcall}, Neta A. and
                 {Bakken}, John A. and {Bastian}, Steven and
                 {Berman}, Eric and {Bernardi}, Mariangela and
                 others},
        title = "{The Sloan Digital Sky Survey: Technical Summary}",
      journal = {The Astronomical Journal},
         year = 2000,
        volume = {120},
        pages = {1579-1587},
          doi = {10.1086/301513},
archivePrefix = {arXiv},
       eprint = {astro-ph/0006396},
       adsurl = {https://ui.adsabs.harvard.edu/abs/2000AJ....120.1579Y}
}

@ARTICLE{2009ApJS..182..543A,
       author = {{Abazajian}, Kevork N. and {Adelman-McCarthy}, Jennifer K.
                 and {Ag{\"u}eros}, Marcel A. and {Allam}, Sahar S.
                 and {Allende Prieto}, Carlos and {An}, Deokkeun and
                 {Anderson}, Kurt S.~J. and {Anderson}, Scott F. and
                 {Annis}, James and {Bahcall}, Neta A. and
                 others},
        title = "{The Seventh Data Release of the Sloan Digital Sky Survey}",
      journal = {The Astrophysical Journal Supplement Series},
         year = 2009,
        volume = {182},
       number = {2},
        pages = {543-558},
          doi = {10.1088/0067-0049/182/2/543},
archivePrefix = {arXiv},
       eprint = {0812.0649},
       adsurl = {https://ui.adsabs.harvard.edu/abs/2009ApJS..182..543A}
}

@ARTICLE{2000A&AS..143...33B,
       author = {{Bonnarel}, F. and {Fernique}, P. and {Bienaym{\'e}}, O. and {Egret}, D. and {Genova}, F. and {Louys}, M. and {Ochsenbein}, F. and {Wenger}, M. and {Bartlett}, J.~G.},
        title = "{The ALADIN interactive sky atlas. A reference tool for identification of astronomical sources}",
      journal = {\aaps},
         year = 2000,
        month = apr,
       volume = {143},
        pages = {33-40},
          doi = {10.1051/aas:2000331},
       adsurl = {https://ui.adsabs.harvard.edu/abs/2000A&AS..143...33B}
}

@ARTICLE{2023arXiv230916609B,
       author = {{Bai}, Jinze and {Bai}, Shuai and {Chu}, Yunfei and
                 {Cui}, Zeyu and {Dang}, Kai and {Deng}, Xiaodong and
                 {Fan}, Yang and {Ge}, Wenbin and {Han}, Yu and
                 {Huang}, Fei and {Hui}, Binyuan and {Ji}, Luo and
                 {Li}, Mei and {Lin}, Junyang and {Lin}, Runji and
                 {Liu}, Dayiheng and {Liu}, Gao and {Lu}, Chengqiang and
                 {Lu}, Keming and {Ma}, Jianxin and {Men}, Rui and
                 {Ren}, Xingzhang and {Ren}, Xuancheng and {Tan}, Chuanqi and
                 {Tan}, Sinan and {Tu}, Jianhong and {Wang}, Peng and
                 {Wang}, Shijie and {Wang}, Wei and {Wu}, Shengguang and
                 {Xu}, Benfeng and {Xu}, Jin and {Yang}, An and
                 {Yang}, Hao and {Yang}, Jian and {Yang}, Shusheng and
                 {Yao}, Yang and {Yu}, Bowen and {Yuan}, Hongyi and
                 {Yuan}, Zheng and {Zhang}, Jianwei and {Zhang}, Xingxuan and
                 {Zhang}, Yichang and {Zhang}, Zhenru and {Zhou}, Chang and
                 {Zhou}, Jingren and {Zhou}, Xiaohuan and {Zhu}, Tianhang},
        title = "{Qwen Technical Report}",
      journal = {arXiv e-prints},
         year = 2023,
        month = sep,
          eid = {arXiv:2309.16609},
archivePrefix = {arXiv},
       eprint = {2309.16609},
 primaryClass = {cs.CL},
       adsurl = {https://ui.adsabs.harvard.edu/abs/2023arXiv230916609B}
}

@ARTICLE{2025arXiv250509388Q,
       author = {{Yang}, An and {Li}, Anfeng and {Yang}, Baosong and
                 {Zhang}, Beichen and {Hui}, Binyuan and {Zheng}, Bo and
                 {Yu}, Bowen and {Gao}, Chang and {Huang}, Chengen and
                 {Lv}, Chenxu and {Zheng}, Chujie and {Liu}, Dayiheng and
                 {Zhou}, Fan and {Huang}, Fei and {Hu}, Feng and
                 {Ge}, Hao and {Wei}, Haoran and {Lin}, Huan and
                 {Tang}, Jialong and {Yang}, Jian and {Tu}, Jianhong and
                 {Zhang}, Jianwei and {Yang}, Jianxin and {Yang}, Jiaxi and
                 {Zhou}, Jing and {Zhou}, Jingren and {Lin}, Junyang and
                 {Dang}, Kai and {Bao}, Keqin and {Yang}, Kexin and
                 {Yu}, Le and {Deng}, Lianghao and {Li}, Mei and
                 {Xue}, Mingfeng and {Li}, Mingze and {Men}, Rui and
                 {Zhang}, Pei and {Wang}, Peng and {Zhu}, Qin and
                 {Men}, Rui and {Gao}, Ruize and {Liu}, Shixuan and
                 {Luo}, Shuang and {Li}, Tianhao and {Tang}, Tianyi and
                 {Yin}, Wenbiao and {Ren}, Xingzhang and {Wang}, Xinyu and
                 {Zhang}, Xinyu and {Ren}, Xuancheng and {Fan}, Yang and
                 {Su}, Yang and {Zhang}, Yichang and {Zhang}, Yinger and
                 {Wan}, Yu and {Liu}, Yuqiong and {Wang}, Zekun and
                 {Cui}, Zeyu and {Zhang}, Zhenru and {Zhou}, Zhipeng and
                 {Qiu}, Zihan},
        title = "{Qwen3 Technical Report}",
      journal = {arXiv e-prints},
         year = 2025,
        month = may,
          eid = {arXiv:2505.09388},
archivePrefix = {arXiv},
       eprint = {2505.09388},
 primaryClass = {cs.CL},
       adsurl = {https://ui.adsabs.harvard.edu/abs/2025arXiv250509388Q}
}

@ARTICLE{2023arXiv230213971T,
       author = {{Touvron}, Hugo and {Lavril}, Thibaut and {Izacard}, Gautier and {Martinet}, Xavier and {Lachaux}, Marie-Anne and {Lacroix}, Timoth{\'e}e and {Rozi{\`e}re}, Baptiste and {Goyal}, Naman and {Hambro}, Eric and {Azhar}, Faisal and {Rodriguez}, Aurelien and {Joulin}, Armand and {Grave}, Edouard and {Lample}, Guillaume},
        title = "{LLaMA: Open and Efficient Foundation Language Models}",
      journal = {arXiv e-prints},
         year = 2023,
        month = feb,
          eid = {arXiv:2302.13971},
        pages = {arXiv:2302.13971},
          doi = {10.48550/arXiv.2302.13971},
archivePrefix = {arXiv},
       eprint = {2302.13971},
 primaryClass = {cs.CL},
       adsurl = {https://ui.adsabs.harvard.edu/abs/2023arXiv230213971T}
}

@ARTICLE{2020arXiv200108361K,
       author = {{Kaplan}, Jared and {McCandlish}, Sam and {Henighan}, Tom and {Brown}, Tom B. and {Chess}, Benjamin and {Child}, Rewon and {Gray}, Scott and {Radford}, Alec and {Wu}, Jeffrey and {Amodei}, Dario},
        title = "{Scaling Laws for Neural Language Models}",
      journal = {arXiv e-prints},
         year = 2020,
        month = jan,
          eid = {arXiv:2001.08361},
        pages = {arXiv:2001.08361},
          doi = {10.48550/arXiv.2001.08361},
archivePrefix = {arXiv},
       eprint = {2001.08361},
 primaryClass = {cs.LG},
       adsurl = {https://ui.adsabs.harvard.edu/abs/2020arXiv200108361K}
}

@ARTICLE{2026arXiv260728510A,
       author = {{Anilkumar}, Vysakh and {van Velzen}, Sjoert and {Kowalski}, Marek and {Reusch}, Simeon},
        title = "{Uncertainty-Aware Tidal Disruption Event Classification : A Host-Agnostic Probabilistic Random Forest Approach}",
      journal = {arXiv e-prints},
         year = 2026,
        month = jul,
          eid = {arXiv:2607.28510},
        pages = {arXiv:2607.28510},
          doi = {10.48550/arXiv.2607.28510},
archivePrefix = {arXiv},
       eprint = {2607.28510},
 primaryClass = {astro-ph.HE},
       adsurl = {https://ui.adsabs.harvard.edu/abs/2026arXiv260728510A}
}

@ARTICLE{2001MachL..45....5B,
       author = {{Breiman}, Leo},
        title = "{Random Forests.}",
      journal = {Machine Learning},
         year = 2001,
        month = jan,
       volume = {45},
        pages = {5-32},
          doi = {10.1023/A:1010933404324},
       adsurl = {https://ui.adsabs.harvard.edu/abs/2001MachL..45....5B}
}

@ARTICLE{2025TNSAN.309....1C,
       author = {{Chornock}, R. and {Stein}, R. and {Hammerstein}, E. and {Carney}, J.},
        title = "{ZTF Classification of AT 2025aapf/ZTF25abxcnsf as a likely TDE-featureless}",
      journal = {Transient Name Server AstroNote},
         year = 2025,
        month = oct,
       volume = {309},
        pages = {1},
       adsurl = {https://ui.adsabs.harvard.edu/abs/2025TNSAN.309....1C}
}

@ARTICLE{2025TNSAN.340....1C,
       author = {{Charalampopoulos}, P.},
        title = "{Tentative classification of the optical transient AT 2025afvr as a featureless tidal disruption event.}",
      journal = {Transient Name Server AstroNote},
         year = 2025,
        month = dec,
       volume = {340},
        pages = {1},
       adsurl = {https://ui.adsabs.harvard.edu/abs/2025TNSAN.340....1C}
}

@ARTICLE{2026TNSAN...7....1C,
       author = {{Chornock}, R. and {Hammerstein}, E. and {Stein}, R. and {Carney}, J.},
        title = "{ZTF Classification of AT 2025aljd/ZTF25aclckzl as a likely TDE}",
      journal = {Transient Name Server AstroNote},
         year = 2026,
        month = jan,
       volume = {7},
        pages = {1},
       adsurl = {https://ui.adsabs.harvard.edu/abs/2026TNSAN...7....1C}
}

@ARTICLE{2026TNSAN..37....1H,
       author = {{Hammerstein}, E. and {Chornock}, R. and {Carney}, J. and {Stein}, R. and {Somalwar}, J.},
        title = "{ZTF classification of two new TDEs and one Bowen Fluorescence Flare, and spectra/redshifts for three additional TDEs}",
      journal = {Transient Name Server AstroNote},
         year = 2026,
        month = feb,
       volume = {37},
        pages = {1},
       adsurl = {https://ui.adsabs.harvard.edu/abs/2026TNSAN..37....1H}
}

@ARTICLE{2026TNSCR1793....1H,
       author = {{Hammerstein}, E.},
        title = "{TRex Transient Classification Report for 2026-04-23}",
      journal = {Transient Name Server Classification Report},
         year = 2026,
        month = apr,
       volume = {2026-1793},
        pages = {1},
       adsurl = {https://ui.adsabs.harvard.edu/abs/2026TNSCR1793....1H}
}

@ARTICLE{2025TNSTR.912....1X,
       author = {{Xu}, Z. and {Meng}, D. and {Jiang}, J. and {Wu}, W. and {Liu}, Z. and {Zhao}, J. and {Jia}, Z.},
        title = "{WFST Transient Discovery Report for 2025-03-07}",
      journal = {Transient Name Server Discovery Report},
         year = 2025,
        month = mar,
       volume = {2025-912},
        pages = {1},
       adsurl = {https://ui.adsabs.harvard.edu/abs/2025TNSTR.912....1X}
}

@software{flask2024,
  author    = {{Pallets}},
  title     = {Flask (Version 3.0.1)},
  year      = {2024},
  month     = jan,
  publisher = {PyPI},
  url       = {https://pypi.org/project/Flask/3.0.1/}
}

@ARTICLE{2013A&A...558A..33A,
       author = {{Astropy Collaboration} and {Robitaille}, Thomas P. and {Tollerud}, Erik J. and {Greenfield}, Perry and {Droettboom}, Michael and {Bray}, Erik and {Aldcroft}, Tom and {Davis}, Matt and {Ginsburg}, Adam and {Price-Whelan}, Adrian M. and {Kerzendorf}, Wolfgang E. and {Conley}, Alexander and {Crighton}, Neil and {Barbary}, Kyle and {Muna}, Demitri and {Ferguson}, Henry and {Grollier}, Fr{\'e}d{\'e}ric and {Parikh}, Madhura M. and {Nair}, Prasanth H. and {Unther}, Hans M. and {Deil}, Christoph and {Woillez}, Julien and {Conseil}, Simon and {Kramer}, Roban and {Turner}, James E.~H. and {Singer}, Leo and {Fox}, Ryan and {Weaver}, Benjamin A. and {Zabalza}, Victor and {Edwards}, Zachary I. and {Azalee Bostroem}, K. and {Burke}, D.~J. and {Casey}, Andrew R. and {Crawford}, Steven M. and {Dencheva}, Nadia and {Ely}, Justin and {Jenness}, Tim and {Labrie}, Kathleen and {Lim}, Pey Lian and {Pierfederici}, Francesco and {Pontzen}, Andrew and {Ptak}, Andy and {Refsdal}, Brian and {Servillat}, Mathieu and {Streicher}, Ole},
        title = "{Astropy: A community Python package for astronomy}",
      journal = {\aap},
         year = 2013,
        month = oct,
       volume = {558},
          eid = {A33},
        pages = {A33},
          doi = {10.1051/0004-6361/201322068},
archivePrefix = {arXiv},
       eprint = {1307.6212},
 primaryClass = {astro-ph.IM},
       adsurl = {https://ui.adsabs.harvard.edu/abs/2013A&A...558A..33A}
}

@ARTICLE{2011CSE....13b..22V,
       author = {{Van Der Walt}, St{\'e}fan and {Colbert}, S. Chris and {Varoquaux}, Ga{\"e}l},
        title = "{The NumPy Array: A Structure for Efficient Numerical Computation}",
      journal = {Computing in Science and Engineering},
         year = 2011,
        month = mar,
       volume = {13},
       number = {2},
        pages = {22-30},
          doi = {10.1109/MCSE.2011.37},
archivePrefix = {arXiv},
       eprint = {1102.1523},
 primaryClass = {cs.MS},
       adsurl = {https://ui.adsabs.harvard.edu/abs/2011CSE....13b..22V}
}

@ARTICLE{2019arXiv191201703P,
       author = {{Paszke}, Adam and {Gross}, Sam and {Massa}, Francisco and {Lerer}, Adam and {Bradbury}, James and {Chanan}, Gregory and {Killeen}, Trevor and {Lin}, Zeming and {Gimelshein}, Natalia and {Antiga}, Luca and {Desmaison}, Alban and {K{\"o}pf}, Andreas and {Yang}, Edward and {DeVito}, Zach and {Raison}, Martin and {Tejani}, Alykhan and {Chilamkurthy}, Sasank and {Steiner}, Benoit and {Fang}, Lu and {Bai}, Junjie and {Chintala}, Soumith},
        title = "{PyTorch: An Imperative Style, High-Performance Deep Learning Library}",
      journal = {arXiv e-prints},
         year = 2019,
        month = dec,
          eid = {arXiv:1912.01703},
        pages = {arXiv:1912.01703},
          doi = {10.48550/arXiv.1912.01703},
archivePrefix = {arXiv},
       eprint = {1912.01703},
 primaryClass = {cs.LG},
       adsurl = {https://ui.adsabs.harvard.edu/abs/2019arXiv191201703P}
}

@ARTICLE{2019arXiv191003771W,
       author = {{Wolf}, Thomas and {Debut}, Lysandre and {Sanh}, Victor and {Chaumond}, Julien and {Delangue}, Clement and {Moi}, Anthony and {Cistac}, Pierric and {Rault}, Tim and {Louf}, R{\'e}mi and {Funtowicz}, Morgan and {Davison}, Joe and {Shleifer}, Sam and {von Platen}, Patrick and {Ma}, Clara and {Jernite}, Yacine and {Plu}, Julien and {Xu}, Canwen and {Le Scao}, Teven and {Gugger}, Sylvain and {Drame}, Mariama and {Lhoest}, Quentin and {Rush}, Alexander M.},
        title = "{HuggingFace's Transformers: State-of-the-art Natural Language Processing}",
      journal = {arXiv e-prints},
         year = 2019,
        month = oct,
          eid = {arXiv:1910.03771},
        pages = {arXiv:1910.03771},
          doi = {10.48550/arXiv.1910.03771},
archivePrefix = {arXiv},
       eprint = {1910.03771},
 primaryClass = {cs.CL},
       adsurl = {https://ui.adsabs.harvard.edu/abs/2019arXiv191003771W}
}

@ARTICLE{2023ApJ...949..113G,
       author = {{Gomez}, Sebastian and {Villar}, V. Ashley and {Berger}, Edo and {Gezari}, Suvi and {van Velzen}, Sjoert and {Nicholl}, Matt and {Blanchard}, Peter K. and {Alexander}, Kate. D.},
        title = "{Identifying Tidal Disruption Events with an Expansion of the FLEET Machine-learning Algorithm}",
      journal = {\apj},
         year = 2023,
        month = jun,
       volume = {949},
       number = {2},
          eid = {113},
        pages = {113},
          doi = {10.3847/1538-4357/acc535},
archivePrefix = {arXiv},
       eprint = {2210.10810},
 primaryClass = {astro-ph.HE},
       adsurl = {https://ui.adsabs.harvard.edu/abs/2023ApJ...949..113G}
}

@ARTICLE{2022MNRAS.517..393M,
       author = {{Muthukrishna}, Daniel and {Mandel}, Kaisey S. and {Lochner}, Michelle and {Webb}, Sara and {Narayan}, Gautham},
        title = "{Real-time detection of anomalies in large-scale transient surveys}",
      journal = {\mnras},
         year = 2022,
        month = nov,
       volume = {517},
       number = {1},
        pages = {393-419},
          doi = {10.1093/mnras/stac2582},
archivePrefix = {arXiv},
       eprint = {2111.00036},
 primaryClass = {astro-ph.IM},
       adsurl = {https://ui.adsabs.harvard.edu/abs/2022MNRAS.517..393M}
}

@ARTICLE{2025A&A...703A..95B,
       author = {{Bhardwaj}, Kunal and {Christov}, Asen and {Karpov}, Sergey},
        title = "{A photometric classifier for tidal disruption events in Rubin LSST}",
      journal = {\aap},
         year = 2025,
        month = nov,
       volume = {703},
          eid = {A95},
        pages = {A95},
          doi = {10.1051/0004-6361/202556839},
archivePrefix = {arXiv},
       eprint = {2509.25902},
 primaryClass = {astro-ph.IM},
       adsurl = {https://ui.adsabs.harvard.edu/abs/2025A&A...703A..95B}
}

@ARTICLE{2026ApJ...999..181Z,
       author = {{Zheng}, Ranfang and {Lin}, Zheyu and {Kong}, Xu and {Meng}, Dezheng and {Xu}, Zelin and {Fan}, Lulu and {Jiang}, Ji-an and {Jiang}, Ning and {Lin}, Jie and {Wang}, Tinggui and {Zhu}, Qingfeng and {Li}, Feng and {Liang}, Ming and {Liu}, Hao and {Lou}, Zheng and {Luo}, Wentao and {Tang}, Jinlong and {Wang}, Hairen and {Wang}, Jian and {Xue}, Yongquan and {Yao}, Dazhi and {Zhang}, Hong-fei and {Zhao}, Wen and {Zheng}, Xianzhong and {Zuo}, Yingxi},
        title = "{TTC: Transformer-based TDE Classifier for the Wide Field Survey Telescope (WFST)}",
      journal = {\apj},
         year = 2026,
        month = mar,
       volume = {999},
       number = {2},
          eid = {181},
        pages = {181},
          doi = {10.3847/1538-4357/ae3153},
archivePrefix = {arXiv},
       eprint = {2512.24782},
 primaryClass = {astro-ph.IM},
       adsurl = {https://ui.adsabs.harvard.edu/abs/2026ApJ...999..181Z}
}

@ARTICLE{2025ApJS..278...29L,
       author = {{Lin}, Jie and {Wang}, Tinggui and {Cai}, Minxuan and {Wan}, Zhen and {Li}, Xuzhi and {Fan}, Lulu and {Zhu}, Qingfeng and {Jiang}, Ji-an and {Jiang}, Ning and {Kong}, Xu and {Lin}, Zheyu and {Zhu}, Jiazheng and {Liu}, Zhengyan and {Gao}, Jie and {Li}, Bin and {Li}, Feng and {Liang}, Ming and {Liu}, Hao and {Liu}, Wei and {Luo}, Wentao and {Tang}, Jinlong and {Wang}, Hairen and {Wang}, Jian and {Xue}, Yongquan and {Yao}, Dazhi and {Zhang}, Hongfei and {Zhang}, Xiaoling and {Zhao}, Wen and {Zheng}, Xianzhong},
        title = "{Minute-cadence Observations of the Galactic Plane with the Wide Field Survey Telescope (WFST): Overview, Methodology, and Early Results}",
      journal = {\apjs},
         year = 2025,
        month = may,
       volume = {278},
       number = {1},
          eid = {29},
        pages = {29},
          doi = {10.3847/1538-4365/adc0fc},

        }

@ARTICLE{2025arXiv250115018C,
       author = {{Cai}, Minxuan and {Xu}, Zelin and {Fan}, Lulu and {Wan}, Zhen and {Liu}, Binyang and {Kong}, Xu and {Hu}, Weida and {Hu}, Lei and {Zhu}, Qing-feng and {Li}, Guoliang and {Lin}, Jie and {Fang}, Min and {Jiang}, Ji-an and {Xue}, Yongquan and {Zhen}, Xianzhong and {Wang}, Tinggui},
        title = "{The 2.5-meter Wide Field Survey Telescope Real-time Data Processing Pipeline I: From raw data to alert distribution}",
      journal = {arXiv e-prints},
         year = 2025,
        month = jan,
          eid = {arXiv:2501.15018},
        pages = {arXiv:2501.15018},
          doi = {10.48550/arXiv.2501.15018},
archivePrefix = {arXiv},
       eprint = {2501.15018},
 primaryClass = {astro-ph.IM},
       adsurl = {https://ui.adsabs.harvard.edu/abs/2025arXiv250115018C}
}

@ARTICLE{2021arXiv210713586L,
       author = {{Liu}, Pengfei and {Yuan}, Weizhe and {Fu}, Jinlan and {Jiang}, Zhengbao and {Hayashi}, Hiroaki and {Neubig}, Graham},
        title = "{Pre-train, Prompt, and Predict: A Systematic Survey of Prompting Methods in Natural Language Processing}",
      journal = {arXiv e-prints},
         year = 2021,
        month = jul,
          eid = {arXiv:2107.13586},
        pages = {arXiv:2107.13586},
          doi = {10.48550/arXiv.2107.13586},
archivePrefix = {arXiv},
       eprint = {2107.13586},
 primaryClass = {cs.CL},
       adsurl = {https://ui.adsabs.harvard.edu/abs/2021arXiv210713586L}
}

@ARTICLE{2022arXiv220607682W,
       author = {{Wei}, Jason and {Tay}, Yi and {Bommasani}, Rishi and {Raffel}, Colin and {Zoph}, Barret and {Borgeaud}, Sebastian and {Yogatama}, Dani and {Bosma}, Maarten and {Zhou}, Denny and {Metzler}, Donald and {Chi}, Ed H. and {Hashimoto}, Tatsunori and {Vinyals}, Oriol and {Liang}, Percy and {Dean}, Jeff and {Fedus}, William},
        title = "{Emergent Abilities of Large Language Models}",
      journal = {arXiv e-prints},
         year = 2022,
        month = jun,
          eid = {arXiv:2206.07682},
        pages = {arXiv:2206.07682},
          doi = {10.48550/arXiv.2206.07682},
archivePrefix = {arXiv},
       eprint = {2206.07682},
 primaryClass = {cs.CL},
       adsurl = {https://ui.adsabs.harvard.edu/abs/2022arXiv220607682W}
}

@ARTICLE{2012ApJ...753...30S,
       author = {{Stern}, Daniel and {Assef}, Roberto J. and {Benford}, Dominic J. and {Blain}, Andrew and {Cutri}, Roc and {Dey}, Arjun and {Eisenhardt}, Peter and {Griffith}, Roger L. and {Jarrett}, T.~H. and {Lake}, Sean and {Masci}, Frank and {Petty}, Sara and {Stanford}, S.~A. and {Tsai}, Chao-Wei and {Wright}, E.~L. and {Yan}, Lin and {Harrison}, Fiona and {Madsen}, Kristin},
        title = "{Mid-infrared Selection of Active Galactic Nuclei with the Wide-Field Infrared Survey Explorer. I. Characterizing WISE-selected Active Galactic Nuclei in COSMOS}",
      journal = {\apj},
         year = 2012,
        month = jul,
       volume = {753},
       number = {1},
          eid = {30},
        pages = {30},
          doi = {10.1088/0004-637X/753/1/30},
archivePrefix = {arXiv},
       eprint = {1205.0811},
 primaryClass = {astro-ph.CO},
       adsurl = {https://ui.adsabs.harvard.edu/abs/2012ApJ...753...30S}
}

@ARTICLE{2019ApJ...872..198V,
       author = {{van Velzen}, Sjoert and {Gezari}, Suvi and {Cenko}, S. Bradley and {Kara}, Erin and {Miller-Jones}, James C.~A. and {Hung}, Tiara and {Bright}, Joe and {Roth}, Nathaniel and {Blagorodnova}, Nadejda and {Huppenkothen}, Daniela and {Yan}, Lin and {Ofek}, Eran and {Sollerman}, Jesper and {Frederick}, Sara and {Ward}, Charlotte and {Graham}, Matthew J. and {Fender}, Rob and {Kasliwal}, Mansi M. and {Canella}, Chris and {Stein}, Robert and {Giomi}, Matteo and {Brinnel}, Valery and {van Santen}, Jakob and {Nordin}, Jakob and {Bellm}, Eric C. and {Dekany}, Richard and {Fremling}, Christoffer and {Golkhou}, V. Zach and {Kupfer}, Thomas and {Kulkarni}, Shrinivas R. and {Laher}, Russ R. and {Mahabal}, Ashish and {Masci}, Frank J. and {Miller}, Adam A. and {Neill}, James D. and {Riddle}, Reed and {Rigault}, Mickael and {Rusholme}, Ben and {Soumagnac}, Maayane T. and {Tachibana}, Yutaro},
        title = "{The First Tidal Disruption Flare in ZTF: From Photometric Selection to Multi-wavelength Characterization}",
      journal = {\apj},
         year = 2019,
        month = feb,
       volume = {872},
       number = {2},
          eid = {198},
        pages = {198},
          doi = {10.3847/1538-4357/aafe0c},
archivePrefix = {arXiv},
       eprint = {1809.02608},
 primaryClass = {astro-ph.HE},
       adsurl = {https://ui.adsabs.harvard.edu/abs/2019ApJ...872..198V}
}

@ARTICLE{2023ApJ...955L...6Y,
       author = {{Yao}, Yuhan and {Ravi}, Vikram and {Gezari}, Suvi and {van Velzen}, Sjoert and {Lu}, Wenbin and {Schulze}, Steve and {Somalwar}, Jean J. and {Kulkarni}, S.~R. and {Hammerstein}, Erica and {Nicholl}, Matt and {Graham}, Matthew J. and {Perley}, Daniel A. and {Cenko}, S. Bradley and {Stein}, Robert and {Ricarte}, Angelo and {Chadayammuri}, Urmila and {Quataert}, Eliot and {Bellm}, Eric C. and {Bloom}, Joshua S. and {Dekany}, Richard and {Drake}, Andrew J. and {Groom}, Steven L. and {Mahabal}, Ashish A. and {Prince}, Thomas A. and {Riddle}, Reed and {Rusholme}, Ben and {Sharma}, Yashvi and {Sollerman}, Jesper and {Yan}, Lin},
        title = "{Tidal Disruption Event Demographics with the Zwicky Transient Facility: Volumetric Rates, Luminosity Function, and Implications for the Local Black Hole Mass Function}",
      journal = {\apjl},
         year = 2023,
        month = sep,
       volume = {955},
       number = {1},
          eid = {L6},
        pages = {L6},
          doi = {10.3847/2041-8213/acf216},
archivePrefix = {arXiv},
       eprint = {2303.06523},
 primaryClass = {astro-ph.HE},
       adsurl = {https://ui.adsabs.harvard.edu/abs/2023ApJ...955L...6Y}
}

@ARTICLE{2018ApJS..238...15H,
       author = {{Hung}, T. and {Gezari}, S. and {Cenko}, S.~B. and {van Velzen}, S. and {Blagorodnova}, N. and {Yan}, Lin and {Kulkarni}, S.~R. and {Lunnan}, R. and {Kupfer}, T. and {Leloudas}, G. and {Kong}, A.~K.~H. and {Nugent}, P.~E. and {Fremling}, C. and {Laher}, Russ R. and {Masci}, F.~J. and {Cao}, Y. and {Roy}, R. and {Petrushevska}, T.},
        title = "{Sifting for Sapphires: Systematic Selection of Tidal Disruption Events in iPTF}",
      journal = {\apjs},
         year = 2018,
        month = oct,
       volume = {238},
       number = {2},
          eid = {15},
        pages = {15},
          doi = {10.3847/1538-4365/aad8b1},
archivePrefix = {arXiv},
       eprint = {1712.04936},
 primaryClass = {astro-ph.HE},
       adsurl = {https://ui.adsabs.harvard.edu/abs/2018ApJS..238...15H}
}

@ARTICLE{wu2026fainttidaldisruptionevents,
       author = {{Wu}, Mingxin and {Jiang}, Ning and {Zhu}, Jiazheng and {Lyu}, Jianwei and {Lin}, Zheyu and {Wang}, Yibo and {Wang}, Tinggui and {Wang}, Chengyi and {Wu}, Weiyu and {Lin}, Jie and et al.},
        title = "{Two Faint Tidal Disruption Events Discovered in a Pilot Search with the Wide Field Survey Telescope}",
      journal = {\apj},
         year = 2026,
        month = dec,
       volume = {1013},
       number = {2},
          eid = {190},
        pages = {190},
          doi = {10.3847/1538-4357/aec5c9},
       adsurl = {https://scixplorer.org/abs/2026ApJ..1013..190W}
}
\bibliographystyle{aasjournalv7}



\end{document}